\pdfoutput=1
\documentclass[aps,prd,twocolumn,10pt,superscriptaddress,nofootinbib,nobibnotes,nolongbibliography]{revtex4-2}

\usepackage{amssymb}
\usepackage{graphicx}
\usepackage{amsmath}
\usepackage{multirow}
\usepackage{booktabs}
\usepackage{setspace}
\usepackage{verbatim}
\usepackage{color}
\usepackage[normalem]{ulem}
\usepackage{arydshln}
\usepackage[utf8]{inputenc}
\usepackage[table,xcdraw]{xcolor}
\usepackage{physics}

\usepackage[english]{babel}
\usepackage{hyperref}

\begin{document}
\title{Dwarf Galaxy Reticulum II's MeerKAT L-Band Observation II: Constraining Axion-Like Particle Dark Matter}

\author{Phillip Badenhorst}
    \affiliation{Department of Physics, Stellenbosch University, Matieland 7602, South Africa}

\author{Wen-Qing Guo}
    \affiliation{Department of Physics, Stellenbosch University, Matieland 7602, South Africa}

\author{Yin-Zhe Ma}
\email[Corresponding author: ]{mayinzhe@sun.ac.za}
\thanks{South Africa Research Chair (SARChI)}
    \affiliation{Department of Physics, Stellenbosch University, Matieland 7602, South Africa}
    
\author{Michael Sarkis}
    \affiliation{Department of Physics, Stellenbosch University, Matieland 7602, South Africa}
    
\author{Qiang Yuan}
    \affiliation{Key Laboratory of Dark Matter and Space Astronomy, Purple Mountain Observatory,
Chinese Academy of Sciences, Nanjing 210023, China}

\author{Gyula I.G. J\'{o}zsa}
    \affiliation{Max-Planck-Institut für Radioastronomie, Auf dem Hügel 69, 53121 Bonn, Germany}
    \affiliation{Centre for Radio Astronomy Techniques and Technologies (RATT), Department of Physics and Electronics, Rhodes University, Makhanda 6140, South Africa}

\author{Steven Murray}
    \affiliation{Department of Physics, Stellenbosch University, Matieland 7602, South Africa}

\author{Nick Houston}
    \affiliation{Institute of Theoretical Physics, School of Physics and Optoelectronic Engineering, Beijing University of Technology, Beijing 100124, China}

\author{Roland M. Crocker}
\affiliation{Research School of Astronomy and Astrophysics, Australian National University, Canberra, ACT 2611, Australia}
    
\begin{abstract}
Axions and axion-like particles (ALPs) are well-motivated dark matter candidates that can convert into photons in the presence of strong magnetic fields. In this work, we report interferometric radio observations of the ultra-faint dwarf spheroidal galaxy Reticulum~II (RetII) with the MeerKAT telescope at L-band, targeting the radio signal produced by resonant ALP-to-photon conversion in the corona of magnetic white dwarfs (MWDs). Since individual MWDs in RetII cannot be spatially resolved, we model the collective radio emission from the unresolved MWD population by combining a stellar-evolution-based estimate of the MWD number, the observed distributions of their magnetic field strength, stellar mass, coronal temperature, and the stellar spatial distribution of RetII characterized by a Zhao--Hernquist profile. We perform a high-resolution spectral line search across the MeerKAT L-band and apply a spectral matched filter to extract the ensemble signal, whose bandwidth is set by the Doppler broadening due to the velocity dispersion of the MWD population. Finding no evidence of an ALP-induced radio excess, we place 95\% credible upper limits on the ALP--photon coupling constant $|g_{a\gamma\gamma}|$, yielding a median constraint of $|g_{a\gamma\gamma}| \lesssim 4.76\times10^{-10}\,{\rm GeV}^{-1}$ across the unflagged channels, corresponding to the mass range of $3.6$--$7.0\,\mu{\rm eV}$.
\end{abstract}

\maketitle

\section{Introduction} \label{sec:intro}
The existence of dark matter (DM) is robustly supported by a wealth of astrophysical and cosmological observations. Within the concordance $\Lambda$CDM framework, cosmic microwave background (CMB) measurements indicate that DM accounts for approximately 25\% of the universe's total energy density \citep{Planck:2018vyg}. Elucidating the particle nature of DM therefore remains a central pursuit in modern physics.

To facilitate efficient structure formation, DM must be sufficiently cold and stable over cosmological timescales, with only extremely weak interactions with Standard Model (SM) particles \citep{Blumenthal:1984bp}. Weakly Interacting Slim Particles (WISPs), characterized by sub-eV masses, are compelling candidates satisfying these criteria \citep{Ringwald:2012hr, Arias:2012az}. Among them, axion-like particles (ALPs) are particularly well motivated \citep{Arias:2012az, Marsh:2015xka, Irastorza:2018dyq, Co:2020xlh}, often arising as natural extensions of the SM in string-inspired theories \citep{Irastorza:2018dyq}. Besides being thermally produced, ALPs can be generated non-thermally via the misalignment mechanism in the early universe, spanning a broad range of ALP masses $10^{-20}\,{\rm eV} \leq m_{a} \leq 10^{0}\,{\rm eV}$ \citep{Preskill:1982cy, Abbott:1982af, Dine:1982ah, Adams:2022pbo}.

Crucially, ALPs are generally decoupled from the Peccei-Quinn (PQ) mechanism \citep{Irastorza:2021tdu}, rendering the ALP--photon coupling $g_{a\gamma\gamma}$ independent of the ALP mass $m_{a}$. This coupling is defined through the interaction
\begin{equation}
    \mathcal{L}_{a\gamma} = -\frac{1}{4}\,g_{a\gamma\gamma}\,a\,F_{\mu\nu}\tilde{F}^{\mu\nu} = g_{a\gamma\gamma}\,a\,\mathbf{E}\cdot\mathbf{B},
    \label{eq:Lagrangian}
\end{equation}
where $a$ is the ALP field and $F_{\mu\nu}$ the electromagnetic field tensor, so that $g_{a\gamma\gamma}$ has dimensions of inverse energy and is quoted in ${\rm GeV}^{-1}$. In an external magnetic field this term mixes ALPs and photons, enabling the conversion of ALPs into photons via the Primakoff effect, as well as their radiative decay into photon pairs. These processes underpin ALP searches in laboratory experiments \citep{Bahre:2013ywa, ADMX:2019uok} and astrophysical observations \citep{Fermi-LAT:2016nkz, CAST:2017uph, Xia:2019yud, Li:2020pcn, Caputo:2018vmy, Caputo:2018ljp, Guo:2024oqo, Guo:2026cre,Zhou:2022yxp}.

Compact stars have recently emerged as promising targets for ALP DM conversion searches. Neutron stars \citep{Hook:2018iia, Safdi:2018oeu, Witte:2021arp, Battye:2021xvt, Foster:2022fxn, Zhou:2022yxp, Li:2025zgp} and magnetic white dwarfs (MWDs) \citep{Wang:2021wae, Wang:2021hfb, Dessert:2022yqq} are viable targets in this respect, since they are end products of stellar evolution and feature intense gravitational fields that enhance the local DM density as well as extremely strong magnetic fields that amplify the ALP-to-photon conversion probability. Importantly, the  plasma surrounding compact stars endows photons with an effective mass, enabling resonant conversion of ALPs to photons when the plasma frequency equals the ALP mass, $\omega_{\rm p} = m_{a}$, which maximizes the conversion probability. In addition, nearby dwarf spheroidal galaxies (dSphs) provide a complementary advantage \citep{Simon:2019nxf}, because they are DM-dominated systems with negligible astrophysical foregrounds due to the absence of recent star formation, and they are expected to host substantial populations of compact stellar remnants. The combination of a large DM reservoir and a rich population of compact stars makes dwarf galaxies well suited for this class of searches.

Reticulum~II (RetII) is one of the most dark matter-dominated of the ultra-faint dSphs, and has accordingly been the target of many DM searches, including searches for the annihilation and decay of Weakly Interacting Massive Particles (WIMPs)~\cite{Bonnivard:2015xpq, Duerr_2016, PhysRevD.102.062001} and radio searches for ALPs~\cite{Caputo:2018vmy, Taoso_2020, Ayad_2022}. The latter target the stimulated decay of ALP dark matter into photon pairs in the DM halo itself, a signal set by the dark matter column density alone. Resonant conversion in the magnetic fields of compact stars instead depends on the stellar population of the galaxy, and probes $g_{a\gamma\gamma}$ through a different mechanism; for MWDs it has so far been studied for nearby individual white dwarf \cite{Dessert:2022yqq} and the globular cluster $\omega$~Centauri~\cite{Wang:2021wae, Wang:2021hfb}, but not RetII.

Our analysis differs from previous ALP searches in three respects. First, it combines interferometric imaging with aperture photometry to measure the signal of an extended stellar population. Previous interferometric searches targeted single neutron stars, the Galactic Centre magnetar with the VLA~\cite{Darling2020PRL, Darling2020ApJL, Battye2022VLA}, and the isolated neutron star J0806.4$-$4123 with MeerKAT~\cite{Zhou:2022yxp, Li:2025zgp}, while single-dish searches toward the Galactic Centre neutron star population have relied on spectra~\cite{Foster:2022fxn}. Since the synthesized beam of MeerKAT ($\approx 15''$) is much smaller than the stellar extent of RetII, the signal can be measured in an aperture matched to the distribution of the MWDs, with the background measured in the same image and channel from the surrounding sky, and continuum sources are subtracted in the visibilities rather than averaged into the spectrum of the target. Second, it covers the ALP mass range $3.65 \le m_a \le 6.97\,\mu{\rm eV}$ continuously in a single observation, with a trial mass at every channel and the same signal model throughout, whereas previous radio searches in this range covered narrower or discontinuous windows~\cite{Foster:2020pgt, Zhou:2022yxp, Li:2025zgp, Darling2020ApJL} and haloscopes probe only narrow windows per tuning; the large number of channels also allows the noise to be calibrated empirically and its Gaussianity to be verified. Third, it models an unresolved population of MWDs explicitly, integrating the flux of a single star over the distributions of field strength, mass, coronal temperature and orientation, and over the positions of the stars within the dark matter halo, with the single-star flux computed via ray-tracing, whereas previous studies of MWDs assumed radial trajectories and were sensitivity forecasts~\cite{Wang:2021wae, Wang:2021hfb}.

The structure of this paper is as follows: Section~\ref{sec:prod} describes the theoretical framework for the expected ALP-induced radio signal, from an individual MWD to the collective emission of the full population in RetII. Section~\ref{sec:obs} details the observations, the data reduction and the aperture photometry with which this signal is measured. Section~\ref{sec:likelihood} describes the likelihood analysis and Bayesian upper limits. Section~\ref{sec:results} presents the resulting constraints on the ALP DM parameter space. We conclude with Section~\ref{sec:conclusions}, summarizing our main results. Throughout, we use natural units, $\hbar = c = k_{\rm B} = 1$, so that the ALP mass, photon energy and plasma frequency are quoted in eV. Where astrophysical quantities enter in conventional units, namely coronal temperatures in K and velocities in ${\rm km\,s^{-1}}$, we keep $k_{\rm B}$ and $c$ explicit. 

\section{Theoretical Framework for ALP--Photon Conversion} \label{sec:prod}

Stars with main-sequence masses below $\sim8\, \rm M_{\odot}$ end their nuclear evolution as white dwarfs~\cite{Fontaine2001, Heger:2002by}. Stellar systems as old as RetII ($\sim 12$--$13\,{\rm Gyr}$) require progenitor initial masses between $0.9\, \rm M_{\odot} \lesssim M \lesssim 8.0\, \rm M_{\odot}$ to evolve off the main sequence, as lower-mass stars remain in the hydrogen-burning phase. A fraction of white dwarfs are strongly magnetic, with fields spanning several ${\rm kG}$ to $\sim 10^{3}\,{\rm MG}$ that may originate from fossil fields inherited from their progenitors~\cite{Ferrario2020}, dynamo processes during the crystallization phase~\cite{Bagnulo2021, Bagnulo2024, Mohapatra:2024sdz}, or accretion dynamos~\cite{Mohapatra:2024sdz}. Since the conversion probability scales as the square of the field strength, the signal of a population is hence dominated by its strongest-field members. We model only the MWDs of RetII (Appendix~\ref{app:NvM}).

To compute the ALP-induced radio signals from a population of MWDs, we first characterize the signal expected from a single object. This requires a description of the magnetic field configuration, the coronal plasma distribution, the local dark matter density, and the ray-tracing procedure. We detail each of these in turn.

\subsection{Individual Magnetic White Dwarf}\label{sub:individualMWD}
The magnetic field of an isolated MWD is well described by a dipole configuration, consistent with observations~\cite{Dessert2019, Ferrario2020, Bagnulo2024}
\begin{equation} 
    \textbf{B}(r)=\frac{B_{0}}{2}\frac{R_{\rm WD}^{3}}{r^{3}}(3(\hat{\textbf{m}}\cdot \hat{\textbf{r}})\hat{\textbf{r}}-\hat{\textbf{m}}), 
\end{equation} 
where $B_{0}$ is the polar magnetic field strength, $R_{\rm WD}$ is the stellar radius, and $\hat{\mathbf{m}}$ and $\hat{\mathbf{r}}$ are unit vectors along the magnetic dipole moment and the radial direction, respectively. The dot product $\hat{\mathbf{m}}\cdot\hat{\mathbf{r}}$ is given by
\begin{equation}\label{eq:mr_dot_product}
    \hat{\textbf{m}}\cdot \hat{\textbf{r}} = \cos{\theta_{\rm m}}\cos{\theta} + \sin{\theta_{\rm m}}\sin{\theta}\cos{\phi}, 
\end{equation} 
where $\theta_{\rm m}$ is the misalignment angle between the dipole moment and the rotation axis (taken to be aligned with the $z$-axis), and $\theta$, $\phi$ are the standard polar angles. Since MWDs rotate slowly and their fields are observed to be approximately symmetric about the rotation axis~\cite{Bagnulo2024}, we set $\theta_{\rm m} = 0$, so that the field is axisymmetric about $\hat{\mathbf{m}}$. The signal received from a MWD then depends on its orientation only through the viewing angle $\Theta$ between the dipole axis $\hat{\mathbf{m}}$ and the line of sight, $\cos\Theta = \hat{\mathbf{m}}\cdot\hat{\mathbf{n}}$, where $\hat{\mathbf{n}}$ is the unit vector from the star towards the observer.

We consider ALP-to-photon conversion occurring in the corona of MWDs, which consists of fully ionized hydrogen plasma. Photons propagating through this medium acquire an effective mass equal to the plasma frequency
\begin{equation}\label{plasma_mass} 
    \omega_{\rm p}=\sqrt{\frac{4\pi \alpha n_{\rm e}}{m_{\rm e}}}, 
\end{equation} 
where $\alpha$ is the fine-structure constant, $m_{\rm e}$ is the electron mass, and $n_{\rm e}$ is the free electron number density. The electron density profile in the corona follows the barometric formula~\cite{Wang:2021wae, Hardy2023}
\begin{equation} 
    n_{\rm e}(r) = n_{\rm e0}\exp\left(-\frac{(r-R_{\rm WD})}{H_{\rm cor}}\right), 
\end{equation} 
where we take $n_{\rm e0} = 4.4\times10^{11}\,{\rm cm^{-3}}$ as the electron density at the coronal base~\cite{Wang:2021wae, Hardy2023}, and the pressure scale height is
\begin{equation} 
    H_{\rm cor} = \frac{k_{\rm B}T_{\rm c} \, R^{2}_{\scriptscriptstyle \rm WD}}{GM_{\scriptscriptstyle\rm WD} \, \mu \, m_{\rm p}}. 
\end{equation} 
Here $G$ is Newton's constant, $k_{\rm B}$ is Boltzmann's constant, $M_{\rm WD}$ is the stellar mass, $m_{\rm p}$ is the proton mass, and the mean molecular weight $\mu = 0.5$ for a fully ionized hydrogen plasma. Following Ref.~\cite{Hardy2023}, the coronal temperature $T_{\rm c}$ is described by a log-normal distribution centered at $\log_{10}(T_{\rm c}/{\rm K}) = 6$ with standard deviation $\sigma_{\log_{10}(T_{\rm c}/{\rm K})} = 1$, which we integrate over $3\le \log_{10}(T_{\rm c}/{\rm K})\le9$ ($\pm 3\sigma$), of which the hottest are not ray-traced (see below).

The ALP dark matter density in the vicinity of a MWD is enhanced relative to the ambient halo density by gravitational focusing. Applying Liouville's theorem together with energy conservation, and assuming a Maxwell--Boltzmann velocity distribution, the density profile takes the form in the strong-focusing limit~\cite{Hook:2018iia, Leroy:2019ghm}
\begin{equation}\label{rho_WD}
    \rho_{a}(r) = \frac{2\rho_{\rm halo}}{\sqrt{\pi}} \sqrt{\frac{2GM_{\rm WD}}{r}}\,\frac{1}{v_{0}},
\end{equation}
where $r$ is the distance from the centre of the white dwarf, 
$\rho_{\rm halo}$ is the ambient ALP dark matter density of the 
surrounding halo (Eq.~\eqref{eq:einasto}), and 
$v_{0} = \sqrt{2}\,\sigma_{\rm DM}$ is the most probable speed of 
the ALP dark matter at asymptotic distances, with $\sigma_{\rm DM}$ 
the one-dimensional velocity dispersion of the ALP dark matter halo. 
This strong-focusing approximation holds where the local escape speed 
$\sqrt{2GM_{\rm WD}/r}$ greatly exceeds $v_{0}$; far from the white 
dwarf the density asymptotes to $\rho_{\rm halo}$.

In a strongly magnetized plasma satisfying $ e|\mathbf{B}|/m_{\rm e} \gg \omega_{\rm p}$, the only electromagnetic mode that can be resonantly excited by ALP dark matter is the Langmuir-O (L-O) mode. In the non-relativistic plasma limit, its dispersion relation reads~\cite{Witte:2021arp, McDonald2023, McDonald:2023shx}
\begin{equation} 
    E^{2}_{\gamma} = \frac{1}{2}\left(k^{2}+\omega_{\rm p}^{2}+\sqrt{k^{4}+\omega_{\rm p}^{4}+2k^{2}\omega_{\rm p}^{2}(1-2\cos^{2}\theta_{k})}\right), 
\end{equation}
where $E_{\gamma}$ is the photon energy, $k = |\mathbf{k}|$ is the photon momentum, and $\theta_{k}$ is the angle between $\mathbf{k}$ and $\mathbf{B}$. The corresponding ALP-to-photon conversion probability is~\cite{McDonald2023, McDonald:2023shx}
\begin{equation}\label{LO_ConversionP} 
    P_{a\gamma} = \frac{\pi}{2}\frac{g_{a\gamma\gamma}^{2}|\mathbf{B}|^{2}E_{\gamma}^{4}\sin^{2}{\theta_{k}}}{\cos^{2}{\theta_{k}}\,\omega_{\rm p}^{2}(\omega_{\rm p}^{2} - 2E_{\gamma}^{2})+E_{\gamma}^{4}}\frac{1}{|\mathbf{v}_{\rm p}\cdot\nabla_{\mathbf{x}}E_{\gamma}|}, 
\end{equation} 
where $\mathbf{v}_{\rm p} = \mathbf{k}/E_{\gamma}$ is the photon phase velocity. Eq.~\eqref{LO_ConversionP} is the conversion amplitude integrated along the photon trajectory and evaluated by stationary phase about the resonance, the point where the photon dispersion relation is satisfied by the ALP energy and momentum. Away from this point the phase of the integrand oscillates and its contribution cancels, so the probability is set by the length of the resonant region, $\propto 1/|\mathbf{v}_{\rm p}\cdot\nabla_{\mathbf{x}}E_{\gamma}|$, over which the ALP and photon remain in phase. This result holds for $P_{a\gamma}\ll1$. It is evaluated at the point where each ray, traced backwards from the image plane, first reaches the conversion surface.

As photons propagate through the white dwarf corona, they are subject to refraction, reflection, and energy exchange with the plasma. While a full ray-tracing treatment using the L-O dispersion relation provides the most complete picture~\cite{Witte:2021arp, McDonald:2023shx}, it is computationally expensive. Since the coronal plasma is static, no significant energy transfer occurs; furthermore, the exponential density profile of the isotropic corona introduces only small deflections of photon trajectories~\cite{Hardy2023}. It is therefore sufficient to adopt the isotropic dispersion relation, $E_{\gamma}^{2} = k^{2} + \omega_{\rm p}^{2}$, as an accurate approximation to the L-O mode in this environment.

The photon trajectories are then determined by the geodesic equation~\cite{Battye:2021xvt}
\begin{equation}\label{GeodesicEQ} 
    \frac{{\rm d}^{2}x^{\mu}}{{\rm d}\lambda^{2}} + \Gamma^{\mu}_{\alpha \beta} \frac{{\rm d}x^{\alpha}}{{\rm d}\lambda}\frac{{\rm d}x^{\beta}}{{\rm d}\lambda} = -\frac{1}{2}\partial^{\mu}\omega_{\rm p}^{2}, 
\end{equation} 
where $\Gamma^{\mu}_{\alpha\beta}$ is the Christoffel symbol and $\lambda$ is an affine parameter along the ray. Given that the Schwarzschild radius $r_{\rm Sch} = 2GM_{\rm WD}$ satisfies $r_{\rm Sch} \ll R_{\rm WD}$ for typical white dwarf parameters, we work in the flat-space limit. The photon trajectories obtained from Eq.~\eqref{GeodesicEQ} are then used to evaluate the conversion probability in Eq.~\eqref{LO_ConversionP}.

\begin{figure}[htbp]
    \centering
    \includegraphics[width=\linewidth]{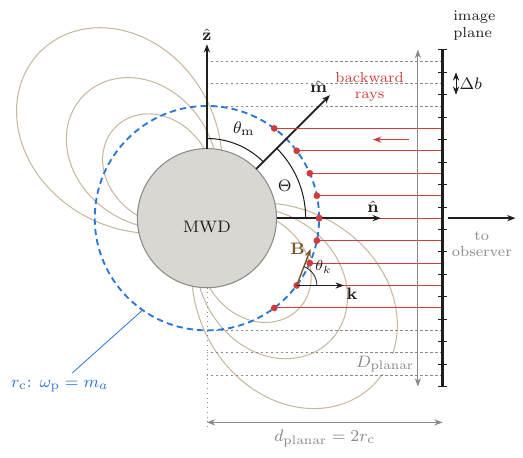}
    \caption{Schematic of the backward ray tracing for a single MWD, in the plane containing the dipole axis $\hat{\mathbf{m}}$ and the line of sight $\hat{\mathbf{n}}$, which are separated by the viewing angle $\Theta$. The rotation axis $\hat{\mathbf{z}}$ is shown at the misalignment angle $\theta_{\rm m}$ from $\hat{\mathbf{m}}$ for illustration, as we set $\theta_{\rm m} = 0$ in our calculation. Rays are traced back from the centre of each cell of side $\Delta b$ in an image plane of diameter $D_{\rm planar}$, placed perpendicular to $\hat{\mathbf{n}}$ at a distance $d_{\rm planar} = 2r_{\rm c}$ from the stellar centre. Each ray is followed to the first point where it reaches the conversion surface $r = r_{\rm c}$ (dashed blue circle), where $\omega_{\rm p} = m_a$ (red points). There the conversion probability $P_{a\gamma}$ of Eq.~\eqref{LO_ConversionP} is evaluated, with $\theta_{k}$ the angle between the photon momentum $\mathbf{k}$ and the local dipole field $\mathbf{B}$ (field lines shown as thin curves). Rays that miss the conversion surface (grey dotted lines) contribute no flux, and the sum over the remaining cells gives the total energy flux (Eq.~\eqref{eq:flux}). Rays are drawn as straight lines, although the calculation includes their small refraction in the corona.}
    \label{fig:raytracing}
\end{figure}

We implement these equations within a backward ray-tracing algorithm~\cite{Leroy:2019ghm, Battye:2021xvt}, illustrated in Fig.~\ref{fig:raytracing}. For each MWD, rays are traced back from an image plane of diameter $D_{\rm planar}$, oriented perpendicular to the line of sight $\hat{\mathbf{n}}$, at the viewing angle $\Theta$ from the dipole axis, and located at a distance $d_{\rm planar}$ from the stellar center. We set $D_{\rm planar} = 3\times10^{7}\,{\rm m}$, chosen to encompass the resonant layer of all but the hottest coronae. The stand-off distance is $d_{\rm planar} = 2\,r_{\rm c}$, where $r_{\rm c} = R_{\rm WD} + H_{\rm cor}\ln(\omega_{\rm p,0}^2/m_a^2)$ is the resonant conversion radius for the plasma frequency at the coronal base $\omega_{\rm p,0}$, which places the plane well outside the resonant layer. The image plane is divided into square cells of side length $\Delta b = 5\times10^{5}\,{\rm m}$. With coarser cells ($\Delta b = 10^{6}\,{\rm m}$) the flux of individual white dwarfs jumps by up to $40\%$ between neighbouring ALP masses as the thin resonant layer crosses cell boundaries; at $\Delta b = 5\times10^{5}\,{\rm m}$ the flux varies smoothly with $m_a$ and agrees with $\Delta b = 2.5\times10^{5}\,{\rm m}$ to $\approx 2\%$. The remaining discretization error appears as steps of $\lesssim 3\%$ in the predicted population signal as a function of $m_a$. For the hottest coronae, the resonant radius lies beyond $2R_{\rm WD}$, where our implementation does not search for conversion, so their flux is set to zero; this affects mainly $T_{\rm c}\gtrsim10^{8}\,{\rm K}$ and can only lower the predicted signal, so the resulting limits are conservative.

The total energy flux from an individual MWD is obtained through~\cite{Leroy:2019ghm, Battye:2021xvt}
\begin{equation}
    F_{a\gamma}=\frac{2\left(\Delta b\right)^{2}}{D^{2}}\sum_{\ell}\left(\frac{\rho_{a,\ell}\,v_{a, \ell}}{4\pi}P_{a\gamma, \ell}\right),
    \label{eq:flux}
\end{equation}
where the sum runs over the cells $\ell$ of the image plane, $\rho_{a,\ell}$ is the ALP density of Eq.~\eqref{rho_WD} at the conversion point $r_\ell$ of the ray through cell $\ell$, and $v_{a,\ell} = \sqrt{2GM_{\rm WD}/r_\ell}$ is the speed of the infalling ALPs there, so that neither depends on $g_{a\gamma\gamma}$ and both depend on $m_a$ only through the conversion radius.

\subsection{Magnetic White Dwarf Population of RetII}\label{subsec:population}
Having characterized the signal from an individual MWD, we now turn to the properties of the MWD population in RetII. This requires specifying the distributions of magnetic field strength, coronal temperature and stellar mass across the population, as well as estimating the total number of isolated MWDs residing within RetII.

To evaluate $F_{a\gamma}$ for each white dwarf we require its mass $M_{\rm WD}$, radius $R_{\rm WD}$, coronal temperature $T_{\rm c}$ and polar field strength $B_{0}$. The radius follows from the mass through the zero-temperature mass-radius relation~\cite{Nauenberg1972}, which agrees with measured white dwarf radii~\cite{Parsons2017}, leaving $M_{\rm WD}$, $T_{\rm c}$ and $B_{0}$ as independent quantities, which we take to be uncorrelated and integrate over.

Spectropolarimetric surveys of the volume-limited sample of white dwarfs within $20\,{\rm pc}$ of the Sun show that the high-field population, with field strengths of $60\,{\rm kG}$--$600\,{\rm MG}$, constitutes approximately $20\%$ of all white dwarfs~\cite{Bagnulo2021}. The incidence of magnetism does not decrease with age and is, if anything, higher among old white dwarfs~\cite{Bagnulo2021, Ferrario2020}, so applying the locally observed fraction and field distribution to the old population of RetII is conservative. We adopt the magnetic field strength distribution of isolated MWDs of \citeauthor{Bagnulo2021}~\cite{Bagnulo2021}, where the Probability Density Function (PDF) is a linear interpolation of $\log P$ in $\log B_{0}$ through the bin centers of the distribution. We also adopt the mass distribution from \citeauthor{Ferrario2020}~\cite{Ferrario2020}, inferred from spectroscopic fitting of large white dwarf samples~\cite{Madej2004, Kepler2007, Ferrario2020}.

Since RetII is an ultra-faint dwarf spheroidal galaxy with an extremely sparse and old stellar population, its white dwarf content cannot be determined by direct observation. We therefore estimate the population through the initial mass function (IMF), which characterizes the mass distribution of stars at birth. We adopt the present-day stellar mass $M_{*} = 7\times10^{3}\,{\rm M_{\odot}}$ predicted by chemical evolution models of RetII~\cite{Alexander2023}, an optimistic estimate compared with the photometric values of $(1$--$3)\times10^{3}\,{\rm M_{\odot}}$~\cite{Sacchi2021, Ji2023}, together with the Kroupa IMF used in those models, $\phi(m) \propto m^{-1.3}$ below $0.5\,{\rm M_{\odot}}$ and $m^{-2.3}$ above~\cite{Kroupa2002}. Since $M_{*}$ is the mass of the stars still alive today, only stars below the main-sequence turnoff mass $M_{\rm TO}$ contribute to it, and it fixes the normalization $N_{0}$ through
\begin{equation}
    M_{*} = N_{0}\int_{M_{\rm l}}^{M_{\rm TO}} m\,\phi(m)\,{\rm d}m ,
\end{equation}
where $M_{\rm l} = 0.1\,{\rm M_{\odot}}$ is the lower mass limit of the IMF, close to the hydrogen-burning limit~\cite{2000ARA&A..38..337C} and $M_{\rm TO} = 0.91\,{\rm M_{\odot}}$ is the main-sequence turnoff mass at $13.8\,{\rm Gyr}$~\cite{Alexander2023}, the age of the Universe, placing an upper bound on the age of RetII. More massive stars have already left the main sequence and are not counted in $M_{*}$. Stars born between $M_{\rm TO}$ and $8\,{\rm M_{\odot}}$ have since become white dwarfs~\cite{Heger:2002by},
\begin{equation}
    N_{\rm WD} = N_{0}\int_{M_{\rm TO}}^{8\,{\rm M_{\odot}}} \phi(m)\,{\rm d}m \simeq 3.1\times10^{3} .
\end{equation}
Accounting for the high-field magnetism fraction of $\sim$20\%~\cite{Bagnulo2021} and the isolation probability $P_{\rm isolated} \simeq 0.78$~\cite{Holberg2009, Toonen2017}, we obtain $N_{\rm MWD} \simeq 479$ isolated high-field MWDs in RetII.

\subsection{Dark Matter and Stellar Spatial Distribution}\label{subsec:distributions}
The spatial distributions of both dark matter and MWDs in RetII are essential inputs to the flux calculation, since the $\rho_{\rm halo}$ at the position of each white dwarf enters Eq.~\eqref{rho_WD}.

Rotation curves of dwarf galaxies generally favor cored profiles over the cusped profiles predicted by N-body simulations~\cite{Burkert1995}. We adopt the Einasto profile fitted to the stellar kinematics of RetII~\cite{Bonnivard:2015xpq} for the halo density as a function of galactocentric radius $r$,
\begin{equation}\label{eq:einasto}
    \rho_{\rm halo}(r) = \rho_{0}\exp \left[-\frac{2}{\alpha_{\rm E}}\left(\left(\frac{r}{r_{\rm s}}\right)^{\alpha_{\rm E}} - 1\right)\right],
\end{equation}
with best-fit parameters $\alpha_{\rm E} = 0.711$, $r_{\rm s} = 0.10\,{\rm kpc}$, and $\rho_{0} = 6.28\,{\rm GeV\,cm^{-3}}$.

Since the spatial position of each MWD determines the local dark matter density it experiences, the stellar number density profile of RetII is also required. We assume that the MWDs trace the overall stellar distribution. In dense systems such as globular clusters this would fail, as two-body relaxation segregates the heavier remnants toward the centre, but RetII, with a mean stellar density of only $\sim10^{-2}\,{\rm M_{\odot}\,pc^{-3}}$ within its half-light radius and a potential set by its DM halo, is too sparse for this to operate. We therefore model the MWD number density using a Zhao--Hernquist (ZH) profile~\cite{Zhao1996, Bonnivard:2015xpq}
\begin{equation} \label{ZhaoProfile}
    n_{\rm ZH}(r) = \frac{n_{\rm s}^{*}}{(r/r_{\rm s}^{*})^{\gamma^{*}}[1 + (r/r_{\rm s}^{*})^{\alpha^{*}}]^{(\beta^{*} - \gamma^{*})/\alpha^{*}}}, 
\end{equation}
with best-fitting parameters from photometric data~\cite{Bonnivard:2015xpq}: $r_{\rm s}^{*} = 0.0823\,{\rm kpc}$, $\gamma^{*} = 1.084$, $\beta^{*} = 8.101$, and $\alpha^{*} = 2.854$. The normalization $n_{\rm s}^{*}$ is fixed by requiring the profile to integrate to $N_{\rm MWD}=479$, which is $n_{\rm s}^{*}=2.0\times10^{5}\, \rm kpc^{-3}$.

\begin{figure}[htbp]
    \centering 
    \includegraphics[width=\linewidth]{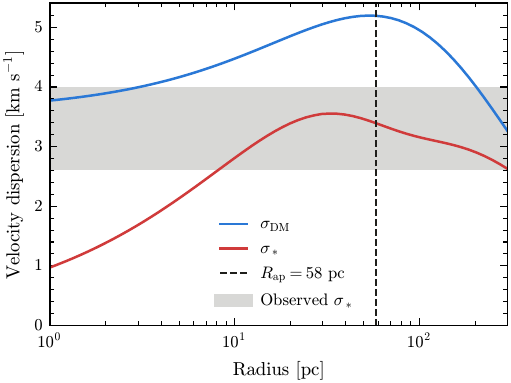} 
    \caption{Velocity dispersion profiles of RetII from the Jeans equation in the potential of the Einasto halo. The blue line indicates the ALP dark matter dispersion, while the red line shows the velocity dispersion of the stellar population. The ZH profile falls off faster than the DM halo beyond $\sim30\,{\rm pc}$ and has a central cusp, so the stars are kinematically colder at all radii. The dashed line marks the radius of the aperture used in the analysis, $58\,{\rm pc}$, and the grey band is the measured stellar velocity dispersion~\cite{Simon2015tfc}.}
    \label{fig:Velocity_Dispersion} 
\end{figure}

The velocity dispersion profiles of RetII are further needed, both for the gravitational focusing of Eq.~\eqref{rho_WD} and for the Doppler broadening of the spectral line. Since too few stellar velocities are available to measure them as a function of radius, we derive them from the Jeans equation under the assumption of dynamical equilibrium. As ultra-faint dwarf galaxies are dark matter-dominated, their gravitational potential $\Phi(r)$ is set almost entirely by the dark matter halo, ${\rm d}\Phi/{\rm d}r = GM_{\rm DM}(r)/r^{2}$. Under spherical symmetry and isotropic velocities, a tracer population with number density $n_{\rm tr}(r)$ moving in this potential has the one-dimensional velocity dispersion~\cite{GalacticDynamics}
\begin{equation}
    \sigma^{2}(r) = \frac{1}{n_{\rm tr}(r)}\int^{\infty}_{r}n_{\rm tr}(r')\,\frac{{\rm d}\Phi}{{\rm d}r'}\,{\rm d}r' ,
    \label{eq:jeans}
\end{equation}
where the integral runs over all radii $r'$ outside $r$. The same profile $n_{\rm tr}$ enters the numerator and the denominator, so its normalization cancels, and since the potential is common to all components, the dispersion depends on the tracer only through the shape of $n_{\rm tr}$. The ALPs trace the halo itself, $n_{\rm tr} = \rho_{\rm halo}$ of Eq.~\eqref{eq:einasto}, which gives $\sigma_{\rm DM}(r)$. The MWDs are stellar remnants that retain the orbits of their progenitors, so they trace the stellar distribution, $n_{\rm tr} = n_{\rm ZH}$ of Eq.~\eqref{ZhaoProfile}, which gives $\sigma_{*}(r)$; this is the same relation used to infer the halo of RetII from its stellar kinematics~\cite{Bonnivard:2015xpq}. Beyond $\sim30\,{\rm pc}$ the ZH profile falls off much more steeply than the halo, so the stars draw less support from large radii and are kinematically colder at all radii (Fig.~\ref{fig:Velocity_Dispersion}). Since a cusp places more dark matter where the MWDs reside, the adopted Einasto fit, which is close to cored, yields a comparatively conservative signal. Projected within the central $\sim 60\,{\rm pc}$, the line-of-sight dispersion of the MWDs is $\sigma_{v} = 3.39\,{\rm km\,s^{-1}}$, in agreement with the measured stellar velocity dispersion of RetII, $3.3 \pm 0.7\,{\rm km\,s^{-1}}$~\cite{Simon2015tfc}; weighting each star by its signal rather than by number gives $3.30\,{\rm km\,s^{-1}}$, a difference that changes the sensitivity of the line search by less than $1\%$.

\subsection{Spectral Line from the Magnetic White Dwarf Population}\label{subsec:spectral_line}

Since the intrinsic properties of individual MWDs in RetII are unknown, we compute the expected energy flux from a white dwarf at galactocentric position $r$, at fixed $m_{a}$ and $g_{a\gamma\gamma}$, by marginalizing over the relevant parameter distributions
\begin{eqnarray}
        \left\langle F(r)\right\rangle &=& \int {\rm d}M_{\rm WD}\,{\rm d}B_{0}\,{\rm d}T_{\rm c}\,{\rm d}\Theta\;
        P(M_{\rm WD})\,P(B_{0})\,P(T_{\rm c}) \nonumber \\
        &\times &  P(\Theta)\,F_{a\gamma}\left(\rho_{\rm halo}(r),v_{0}(r),M_{\rm WD},B_{0},T_{\rm c},\Theta\right), \nonumber \\
    \label{eq:avg_flux}
\end{eqnarray}
where $P(\Theta) = (1/2)\sin\Theta$ on $[0,\pi]$ for isotropically oriented dipoles. The flux depends on the position of the white dwarf only through the factor $\rho_{\rm halo}(r)/v_{0}(r)$ in Eq.~\eqref{rho_WD}, which enters linearly, so that
\begin{equation}
    F_{a\gamma}(r,\ldots) = \frac{\rho_{\rm halo}(r)/v_{0}(r)}{\rho_{\rm halo}(r_{\rm ref})/v_{0}(r_{\rm ref})}\,F_{a\gamma}(r_{\rm ref},\ldots)
\end{equation}
for any reference radius $r_{\rm ref}$, and each combination of $M_{\rm WD}$, $T_{\rm c}$ and $\Theta$ needs to be ray-traced only once. Since $P_{a\gamma}\propto|\mathbf{B}|^{2}$, the $B_{0}$ integral reduces to $\langle B_{0}^{2}\rangle$ over the field distribution of Sec.~\ref{subsec:population}. The remaining integrals are evaluated with a midpoint rule, in 11 bins of $M_{\rm WD}$ on $[0.3, 1.35]\,{\rm M_\odot}$, 9 bins of $\log_{10}(T_{\rm c}/{\rm K})$ on $[3, 9]$, and 2 bins of $\Theta$, $[0,\pi/2]$ and $[\pi/2,\pi]$, each of isotropic weight $1/2$; their midpoints, $\Theta = \pi/4$ and $3\pi/4$, give the same flux by the north--south symmetry of the dipole.

The population signal is dominated by hot coronae. Since $H_{\rm cor} \propto T_{\rm c}$, the resonant layer of a hot corona lies farther from the star and covers a larger area: the flux of a single $0.73\,{\rm M_\odot}$ white dwarf rises by four orders of magnitude between $\log_{10}(T_{\rm c}/{\rm K}) = 3.3$ and $8$. Weighted by the log-normal $P(T_{\rm c})$, coronae hotter than $\sim 2\times10^{6}\,{\rm K}$ provide $\approx 90\%$ of the signal, and those hotter than $10^{7}\,{\rm K}$ about two thirds, so the adopted coronal temperature distribution is a leading astrophysical uncertainty of the predicted signal.

The flux $F_{\rm in}$ from the MWDs within a circular aperture of angular radius $\theta_{\rm ap}$ about the centre of RetII is obtained by weighting $\big\langle F(r)\big\rangle$ with the spatial number density $n_{\rm ZH}(r)$, normalized to the $N_{\rm MWD}$ MWDs of the whole galaxy, and integrating over the volume of the aperture cylinder
\begin{equation}
    F_{\rm in}(\theta_{\rm ap}) = \int_{0}^{R_{\rm ap}} 2\pi R\,{\rm d}R \int_{-\infty}^{\infty}{\rm d}s\,\big\langle F(r)\big\rangle\,n_{\rm ZH}(r),
    \label{eq:Ftot}
\end{equation}
where $s$ is the distance along the line of sight from its point of closest approach to the centre of RetII, so that $r = \sqrt{R^{2}+s^{2}}$ for the projected radius $R$, and $R_{\rm ap}=D\,\theta_{\rm ap}$ is the projected radius of the aperture. Every MWD whose projected position lies within the aperture contributes, not only those within a distance $R_{\rm ap}$ of the centre.

The line of a single MWD is set by the velocity dispersion of the ALPs: in the non-relativistic limit energy conservation gives $\Delta E_{\gamma}/m_{a}\sim\sigma_{\rm rel}^{2}/c^{2}$~\cite{Safdi:2018oeu}, a width of $\mathcal{O}(1)\,{\rm Hz}$, far below the MeerKAT channel width $\Delta\nu_{\rm ch}=26.123\,{\rm kHz}$. The line of the population is broadened instead by the motion of the MWDs, each line being Doppler shifted by the line-of-sight velocity of its star, so that
\begin{equation}\label{eq:doppler}
    \frac{\Delta\nu_{\rm D}}{\nu} \approx \frac{\sigma_{v}}{c},
\end{equation}
where $\sigma_{v}$ is the line-of-sight velocity dispersion of the MWDs. For $\sigma_{v}=3.39\,{\rm km\,s^{-1}}$ this yields $\Delta\nu_{\rm D} \approx 11\,{\rm kHz}$ at $\nu = 1\,{\rm GHz}$ (corresponding to $m_{a} \approx 4.136\,\mu{\rm eV}$). Since each line-of-sight velocity component is Gaussian, we model the line of the population as a Gaussian with standard deviation $\Delta\nu_{\rm D}$. We define the reference flux density of the line as
\begin{equation}
    S_{\rm ref} = \frac{F_{\rm in}}{\Delta\nu_{\rm ch}},
    \label{eq:Sref}
\end{equation}
the flux density the whole line would have if it fell into a single channel.

\section{Observations and Aperture Photometry} \label{sec:obs}

RetII was observed with MeerKAT~\cite{Jonas2016} at L-band ($856$--$1712\,{\rm MHz}$) for a total of 6 hours under the 2022 MeerKAT Open Call (MKT-22149), with 61 of the 64 antennas operational and the correlator recording $32{,}768$ channels of $26.123\,{\rm kHz}$. The array configuration, observing strategy and calibrators are described in our companion paper~\cite{badenhorst2026dwarfgalaxyreticulumiis}.

\subsection{Data Reduction} \label{subsec:reduction}
The flagging, cross-calibration, self-calibration and direction-dependent facet-based calibration follow the same procedure as in our companion paper~\cite{badenhorst2026dwarfgalaxyreticulumiis}, to which we refer the reader for details, and were executed with the \texttt{CARACal} pipeline~\cite{2020ascl.soft06014J}.

The two analyses differ in the final imaging step. Whereas the companion paper images the calibrated data as a multi-frequency synthesis (MFS) image, averaged over all channels, here we require an image of every channel. We therefore replace the final imaging step with the \texttt{CARACal} line worker, normally used for spectral-line work such as mapping neutral hydrogen (HI), which constructs a cube of every unflagged channel at the native resolution of $26.123\,{\rm kHz}$. This resolution is required as the expected line is narrow: its Doppler width is $\Delta\nu_{\rm D} \approx 11\,{\rm kHz}$ at $1\,{\rm GHz}$ (see Sec.~\ref{subsec:spectral_line}), less than half a channel, so any spectral averaging would dilute the signal. Before imaging, the continuum is removed in the visibilities: the self-calibration sky model is subtracted, and the residual continuum is removed by a first-order polynomial fit across frequency, which leaves a line only a few channels wide unaffected.

The self-calibrated continuum images cover $2048\times2048$ pixels at a pixel scale of $2''$. We image the spectral cubes over the central $1200\times1200$ pixels ($40'\times40'$) at the same pixel scale and at the native channel width of $26.123\,{\rm kHz}$.

After flagging the band edges and the frequency ranges dominated by radio-frequency interference (RFI) during calibration, $24{,}124$ of the original $32{,}768$ channels remain. We further flag the known interference windows of GSM-900 ($935$--$963\,{\rm MHz}$), aeronautical DME ($1145$--$1155\,{\rm MHz}$), GNSS L5/E5 and Inmarsat/GNSS L1 ($1525$--$1610\,{\rm MHz}$)~\cite{RFI}, together with Galactic HI emission ($1420.0$--$1420.6\,{\rm MHz}$)~\cite{HIRFI}, leaving $19{,}951$ channels between $882$ and $1685\,{\rm MHz}$ ($3.65 \leq m_a \leq 6.97\,\mu{\rm eV}$).

\subsection{Aperture Photometry} \label{subsec:photometry}

Our goal is to measure, in every frequency channel, the total signal of the MWDs in the centre of RetII over and above the astrophysical background. Aperture photometry does this by comparing a central aperture, which contains the signal, with a background region that measures the level to be subtracted, and gives one number per channel: the background-subtracted intensity, together with its uncertainty.

The key choice is the radius $R_{\rm ap}$ of the aperture. Since the signal comes from a centrally concentrated population while the noise on the mean surface brightness in the aperture depends on the number of beams it contains, the aperture should be the smallest radius that still encloses most of the signal, which maximizes the signal-to-noise ratio. A sensible first guess is the half-light radius of RetII. Its structural parameters were measured soon after its discovery in the Dark Energy Survey~\cite{Bechtol2015, Koposov_2015, Simon2015tfc}, and two apparently discrepant values of the half-light radius were reported: $55 \pm 5\,{\rm pc}$ by \citeauthor{Simon2015tfc}~\cite{Simon2015tfc}, the value adopted in our companion paper~\cite{badenhorst2026dwarfgalaxyreticulumiis}, and $32^{+1.9}_{-1.1}\,{\rm pc}$ ($3.64'$) by \citeauthor{Koposov_2015}~\cite{Koposov_2015}. The difference stems mainly from the strong elongation of RetII, whose ellipticity is $\epsilon \approx 0.60 \pm 0.05$: Simon et al.~\cite{Simon2015tfc} fit an elliptical Plummer profile and quote the semi-major axis $a_{\rm h} \approx 5.9'$, whereas Koposov et al.~\cite{Koposov_2015} quoted the circularized radius $r_{\rm circ} = a_{\rm h}\sqrt{1-\epsilon}$. Circularizing the former gives $r_{\rm circ} \approx 34\,{\rm pc}$, which largely reconciles the two, the remainder being attributable to differences in member selection across the diffuse outskirts.

The half-light radius describes the light, however, not the signal. The flux of each MWD scales with the local dark matter density through gravitational focusing, which is highest at the centre, so the signal is more concentrated than the stars, but it is not confined to the half-light radius: in our model a circle of $32\,{\rm pc}$ contains $40\%$ of the MWDs and $64\%$ of their signal. We therefore choose the aperture by the fraction of the modelled signal it encloses, and adopt $R_{\rm ap} = 58\,{\rm pc}$ ($\theta_{\rm ap} = 6.35'$ at $D = 31.4\,{\rm kpc}$), which contains $90\%$ of the signal and $73\%$ of the MWDs ($\approx 350$). The choice involves a trade-off, as a smaller aperture averages over fewer beams of noise, and in our model the signal-to-noise ratio peaks at $R_{\rm ap} \approx 20\,{\rm pc}$, $1.4$ times higher than at $58\,{\rm pc}$. However, the location of this optimum is strongly model dependent, being set mainly by the inner slope of the dark matter halo profile. A large aperture makes the measurement, and thereby the limits, less sensitive to the assumed spatial distribution. The choice of aperture does not bias the result, since the model prediction is computed for the same aperture and background region as the measurement, so a less favourable choice lowers the signal-to-noise ratio and weakens the limit, but does not shift it, provided the spatial model is correct.

\begin{figure}[htbp]
        \centering
        \includegraphics[width=\linewidth]{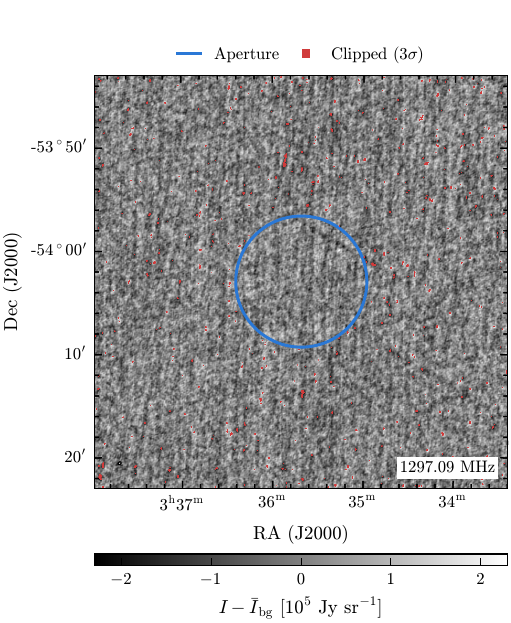} 
        \caption{Aperture photometry of one channel of the RetII cube ($1297.09\,{\rm MHz}$), shown relative to the background level. The blue circle is the aperture ($\theta_{\rm ap} = 6.35'$); every pixel outside it forms the background region. Red pixels lie more than $3\sigma$ from the background median in the iterative clipping ($0.3\%$ of the region) and are excluded from the background estimate. The ellipse in the lower left shows the synthesized beam.}
        \label{fig:line_image}
    \end{figure}

The aperture is thus the circle of radius $\theta_{\rm ap} = 6.35'$ about the centre of RetII, and the background region is every pixel of the $1200\times1200$ pixel ($40'\times40'$) image outside it, as seen in Fig.~\ref{fig:line_image}.

Each channel image is a map of surface brightness in Jy\,beam$^{-1}$. We convert it to specific intensity by dividing by the solid angle of the restoring beam, which we approximate as an elliptical Gaussian with full widths at half maximum $\theta_{\rm BMAJ}$ and $\theta_{\rm BMIN}$,
\begin{equation}
    \Omega_{\rm beam} = \frac{\pi\,\theta_{\rm BMAJ}\,\theta_{\rm BMIN}}{4\ln 2},
    \qquad
    I_{ij} = \frac{I_{ij}^{\rm beam}}{\Omega_{\rm beam}},
    \label{eq:beam_solid_angle}
\end{equation}
so that $I_{ij}$ is the intensity of pixel $j$ in channel $i$ in Jy\,sr$^{-1}$. Throughout, the index $i$ labels channels and $j$ labels pixels. In these units an average over a region is again an intensity, and a region of solid angle $\Omega$ that contains a total flux density $S$ has a mean intensity $S/\Omega$. The background-subtracted intensity in channel $i$ is the difference between the mean intensities in the on-source aperture and in the off-source background region,
\begin{equation}
    I_i^{\rm obs} = \bar{I}_{{\rm in},i} - \bar{I}_{{\rm out},i},
    \qquad
    \bar{I}_{{\rm in},i} = \frac{1}{N^{\rm px}_{\rm in}}\sum_{j\in{\rm in}} I_{ij},
    \label{eq:Iobs_def}
\end{equation}
where $N^{\rm px}_{\rm in}$ is the number of pixels in the aperture; the background mean $\bar{I}_{{\rm out},i}$ is defined in the same way over the background region, after clipping outlying pixels as described below. A line of flux density $S$ spread over the aperture, of solid angle $\Omega_{\rm in}$, therefore raises $I^{\rm obs}_i$ by $S/\Omega_{\rm in}$; this is how the predicted signal of Sec.~\ref{sec:prod} is compared with the data in Sec.~\ref{sec:likelihood}. Since the MWDs extend beyond the aperture, the background region also contains part of the signal, which we account for below.

To judge the significance of $I^{\rm obs}_i$ we also need its uncertainty, which we estimate from the background region. To exclude residual compact sources, the background region statistics are computed with weights $u_{ij} \in \{0,1\}$ that clip outlying pixels,
\begin{equation}
    \bar{I}_{{\rm out},i} = \frac{\sum_j u_{ij}\,I_{ij}}{\sum_j u_{ij}},
    \qquad
    \hat{\sigma}_{{\rm out},i}^2 = \frac{\sum_j u_{ij}\left(I_{ij} - \bar{I}_{{\rm out},i}\right)^2}{\sum_j u_{ij}},
    \label{eq:sigma_RoI}
\end{equation}
where the sums run over the pixels $j$ of the background region in channel $i$. Starting from $u_{ij} = 1$, a pixel is given $u_{ij} = 0$ if it deviates from the median of the retained pixels by more than $3\hat{\sigma}_{{\rm out},i}$, and the statistics are recomputed until no further pixels are rejected (at most five iterations). For Gaussian noise this clipping underestimates the standard deviation by $\approx 1.5\%$, the variance of a Gaussian truncated at the converged threshold, while leaving the mean unbiased. Since the image noise is correlated on the scale of the beam, a region of solid angle $\Omega$ provides $N = \Omega/\Omega_{\rm beam}$ independent measurements rather than its number of pixels. With $N_{\rm in}$ beams in the aperture and $N_{\rm out}$ in the background region, the variance of the background-subtracted intensity is (Appendix~\ref{app:var})
\begin{equation}
    \sigma_i^2 = \hat{\sigma}_{{\rm out},i}^2 \left( \frac{1}{N_{\rm in}} + \frac{1}{N_{\rm out}} \right),
    \label{eq:sigma_spatial}
\end{equation}
where for the adopted aperture $N_{\rm out} = 11.6\,N_{\rm in}$, so that the background region contributes only $8\%$ of the variance.

The MWDs are not confined to the aperture, and those projected onto the background region also contribute to the line spectrum. Their flux, $F_{\rm out}$, follows from Eq.~\eqref{eq:Ftot} with the integral taken over the solid angle $\Omega_{\rm out}$ of the background region instead of the aperture. Since the measured quantity is the difference between the mean intensity of the aperture and that of the background region, Eq.~\eqref{eq:Iobs_def}, the part of the signal in the background region is subtracted together with the background, and the expected background-subtracted intensity of the line is
\begin{equation}
    \frac{F_{\rm in}}{\Omega_{\rm in}} - \frac{F_{\rm out}}{\Omega_{\rm out}} = (1-\kappa)\,\frac{F_{\rm in}}{\Omega_{\rm in}},
    \qquad
    \kappa = \frac{F_{\rm out}}{F_{\rm in}}\,\frac{\Omega_{\rm in}}{\Omega_{\rm out}},
    \label{eq:kappa}
\end{equation}
where $\kappa$ is the mean intensity of the signal in the background region relative to that in the aperture. Because the flux depends on the position of a white dwarf only through $\rho_{\rm halo}(r)/v_{0}(r)$, $\kappa$ depends only on the spatial model and is the same at every ALP mass. For the adopted aperture, the background region contains $10\%$ of the signal of the population, over an area $11.6$ times larger than the aperture, so that $\kappa = 0.0095$. Neglecting it would change the limits on $g_{a\gamma\gamma}$ by only $0.5\%$; we nevertheless include it in the predicted amplitude of the line.

\begin{figure}[htpb]
        \centering
        \includegraphics[width=\linewidth]{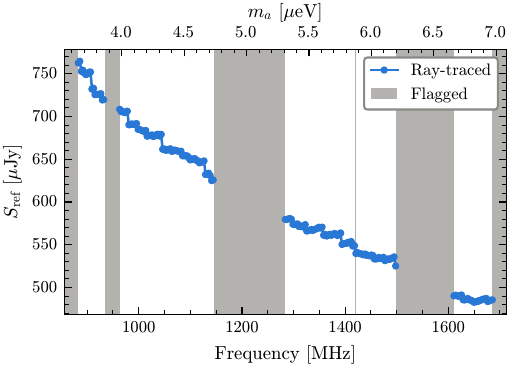} 
        \caption{Predicted reference flux density $S_{\rm ref}$ from the MWD population of RetII over the observing frequency of the MeerKAT L-band, evaluated at a fiducial coupling of $g_{a\gamma\gamma} = 10^{-10}\,{\rm GeV}^{-1}$ within the central aperture $R_{\rm ap} = 58\,{\rm pc}$, $\theta_{\rm ap}=6.35'$. Points mark the ALP masses at which the population integral was ray-traced (every $\approx 3\,{\rm MHz}$); $S_{\rm ref}$ is interpolated monotonically between them. Grey bands mark flagged frequency ranges from the observational data.}
        \label{fig:model_flux}
    \end{figure}

For the adopted aperture, Fig.~\ref{fig:model_flux} shows the predicted spectrum $S_{\rm ref}$ (Eq.~\eqref{eq:Sref}) at a fiducial coupling of $g_{a\gamma\gamma}=10^{-10}\,{\rm GeV}^{-1}$, marginalized over the stellar mass, magnetic field, coronal temperature, viewing angle and spatial distribution.\footnote{The small steps of $S_{\rm ref}$ in Fig.~\ref{fig:model_flux} arise from the resonant layer moving across the finite cells of the ray-tracing image plane as $m_{a}$ changes. These steps affect $g_{95}$ by $\lesssim1\%$.}

\section{Likelihood Analysis} \label{sec:likelihood}

    \begin{figure*}[htbp]
        \centering
        \includegraphics[width=\textwidth]{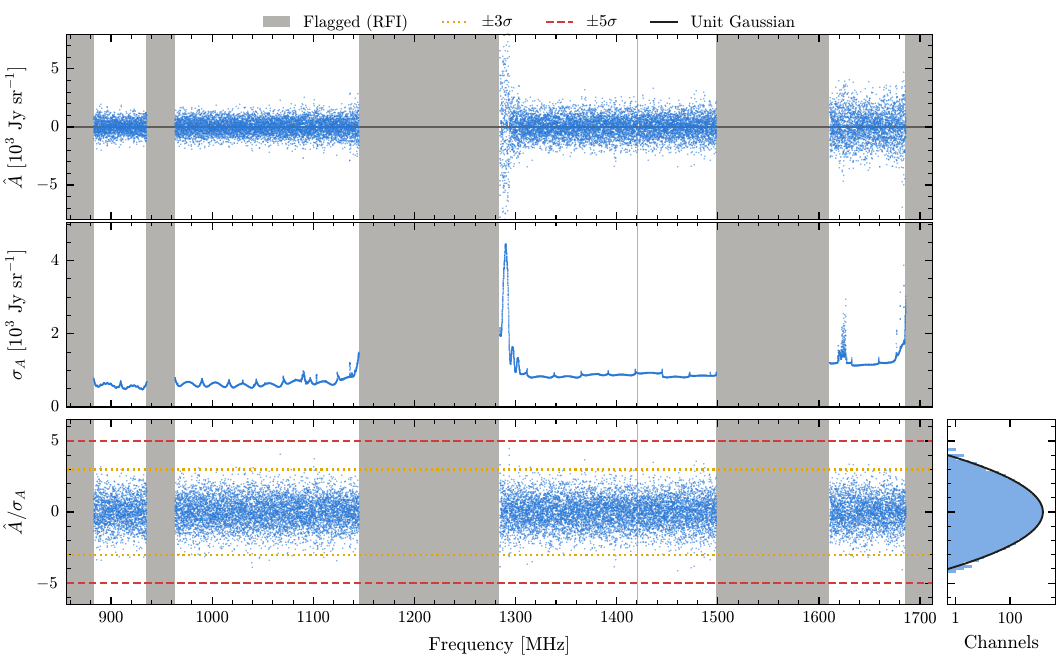} 
        \caption{Spectrum of RetII across the MeerKAT L-band after aperture photometry (Sec.~\ref{subsec:photometry}) and the spectral matched filter (Sec.~\ref{sec:likelihood}). \textbf{Top:} The line amplitude $\hat A_i$ fitted for a line centred on each channel (Eq.~\eqref{eq:A_hat}), as a mean intensity within the aperture. \textbf{Middle:} The noise $\sigma_{A,i}$, calibrated to the channel-to-channel scatter. \textbf{Bottom:} The signal-to-noise ratio $\hat A_i/\sigma_{A,i}$, with the $\pm3\sigma$ (yellow dotted) and $\pm5\sigma$ (red dashed) thresholds; the side panel compares its distribution with a unit Gaussian. Grey bands mark flagged ranges: known interference (GSM-900, DME, GNSS, Inmarsat), Galactic HI emission, and the band edges and ranges most heavily affected by interference, which were removed before the analysis. Of the $19{,}951$ unflagged channels, none deviate by more than $5\sigma$.}
        \label{fig:full_spectrum}
    \end{figure*}

Each frequency channel $i$, centred at $\nu_i$, corresponds to a trial ALP mass $m_a = h\nu_i$. For every trial mass we test whether the spectrum of background-subtracted intensity $I^{\rm obs}_i$, with variance $\sigma_i^2$ (Eqs.~\eqref{eq:Iobs_def} and \eqref{eq:sigma_spatial}), contains the line predicted in Sec.~\ref{sec:prod}, and in its absence place an upper limit on $g_{a\gamma\gamma}$. This requires the shape of the line in the spectrum, a fit of that shape to the data, and a likelihood for the coupling, which we describe in turn.

The line has the Doppler width $\Delta\nu_{\rm D}$ of Eq.~\eqref{eq:doppler}. In units of the channel width, its width is
\begin{equation}
    w_{\rm ch} = \frac{\Delta\nu_{\rm D}}{\Delta\nu_{\rm ch}} = \frac{\nu_i}{\Delta\nu_{\rm ch}}\,\frac{\sigma_v}{c},
    \label{eq:wch_def}
\end{equation}
which ranges from $\approx 0.38$ at $882\,{\rm MHz}$ to $0.73$ at $1685\,{\rm MHz}$, so that the $\pm3\sigma$ extent of the line spans two to four adjacent channels.

For a trial ALP mass $m_a$ whose line is centred on channel $i$, the expected intensity in channel $i+x$ is $b_i + A^{\rm theo}\,p(x)$. Here $p(x)$ is the fraction of a Gaussian line of width $w_{\rm ch}$ that falls in channel offset $x$, with $\sum_x p(x) = 1$, so that the amplitude $A^{\rm theo}$ is the intensity the whole line would have in a single channel. Since $I^{\rm obs}$ is a mean intensity over the aperture, a line of flux density $S_{\rm ref}$ (Eq.~\eqref{eq:Sref}) spread over the solid angle $\Omega_{\rm in}$ has $A_{\rm ref} = (1-\kappa)\,S_{\rm ref}/\Omega_{\rm in}$ at the fiducial coupling $g_{\rm ref} = 10^{-10}\,{\rm GeV}^{-1}$, and since the signal scales as $g_{a\gamma\gamma}^{2}$, $A^{\rm theo}(g_{a\gamma\gamma}) = (g_{a\gamma\gamma}/g_{\rm ref})^{2}A_{\rm ref}$. The constant $b_i$ is a local spectral baseline, distinct from the spatial background already subtracted in $I^{\rm obs}$, that absorbs any offset remaining across the window. The channels are imaged at the native correlator resolution without spectral averaging or smoothing, so we take the noise in adjacent channels to be independent. The $\chi^2$ for this trial mass, minimized over the baseline, is then
\begin{equation}
    \chi^2_i(g_{a\gamma\gamma}) = \min_{b_i}\sum_{x=-7}^{7} \frac{\big[I_{i+x}^{\rm obs} - b_i - A^{\rm theo}\,p(x)\big]^2}{\sigma_{i+x}^{2}},
    \label{eq:chi2_i}
\end{equation}
where flagged channels are omitted from the sum. The line occupies $|x| \lesssim 2$, hence the wider window constrains the baseline. Since the model is linear in $b_i$, the minimization can be carried out analytically (Appendix~\ref{app:profile}). The result is equivalent to subtracting from both the data and the template their means over the window, with each channel weighted by its inverse variance $1/\sigma_{i+x}^{2}$. With the mean-subtracted template $\tilde p(x) = p(x) - \bar p$, Eq.~\eqref{eq:chi2_i} can then be written exactly as
\begin{equation}
    \chi_i^2(g_{a\gamma\gamma}) = \chi^2_{i,\rm min} + \frac{\left(\hat A_i - A^{\rm theo}(g_{a\gamma\gamma})\right)^2}{\sigma_{A,i}^2},
    \label{eq:chi2_filtered}
\end{equation}
with the matched-filter amplitude and its variance
\begin{equation} \label{eq:A_hat}
    \hat A_i = \frac{\sum_x \tilde p(x)\,I^{\rm obs}_{i+x}/\sigma_{i+x}^{2}}{\sum_x \tilde p(x)^2/\sigma_{i+x}^{2}},\quad
    \sigma^2_{A,i} = \left[\sum_x\frac{ \tilde p(x)^2}{\sigma_{i+x}^{2}}\right]^{-1},
\end{equation}
and where $\chi^2_{i,\rm min}$ is the minimum of $\chi^2_i$, reached at $A^{\rm theo} = \hat A_i$.
This is repeated with every channel as the line centre, giving one $\chi^2_i$, and one limit, per trial mass. Since neighbouring fits share most of their channels, the amplitudes of adjacent trial masses are correlated, with a correlation coefficient between neighbouring channels of $0.1$--$0.6$ depending on $w_{\rm ch}$; the correlations measured in the data agree with those expected for independent channel noise. Each limit refers to a single trial mass and depends only on its own amplitude $\hat A_i$, so these correlations do not enter the likelihood; they affect only statistics taken over many trial masses, such as the scatter in the number of channels beyond a given threshold, whose expectation is unchanged.

The spatial scatter of the background region, $\hat\sigma_{\rm out}$, contains not only the thermal noise but also static image structure, such as residual sidelobes and faint sources, that is nearly identical in neighbouring channels. This structure shifts $I^{\rm obs}$ by an amount that is constant across the fit window and is absorbed by the local baseline, so it does not contribute to the uncertainty of $\hat A_i$, and Eq.~\eqref{eq:sigma_spatial} overestimates it. We therefore calibrate $\sigma_{A,i}$ empirically, rescaling it so that the robust (median absolute deviation) scatter of $\hat A_i/\sigma_{A,i}$ is unity over intervals of $\approx 1000$ adjacent channels ($\approx 26\, \rm MHz$). As the median absolute deviation is a robust estimator of scale, the calibration is insensitive to the few channels spanned by the Doppler-broadened line; a signal of appreciable amplitude is therefore not absorbed into the noise estimate, but appears as a significant excess in $\hat A_i/\sigma_{A,i}$. Injection tests on simulated spectra, analysed with the same filter and calibration, confirm that a line injected at up to $50\sigma$ changes the calibration by less than $2\%$ on average and that injected amplitudes are recovered without bias. The rescaling factors lie between $0.34$ and $0.66$, and after calibration the distribution of $\hat A_i/\sigma_{A,i}$ follows a unit Gaussian.

Since the calibrated amplitudes follow a Gaussian distribution, the likelihood function for the coupling parameter $g_{a\gamma\gamma}$ in channel $i$ is
\begin{equation}
    \mathcal{L}_i(g_{a\gamma\gamma}) = \frac{1}{\sqrt{2\pi \sigma_{A,i}^2}} \exp\left(-\frac{\big(\hat A_i - A^{\rm theo}(g_{a\gamma\gamma})\big)^2}{2\sigma_{A,i}^2}\right)\,.
\end{equation}

To determine the upper limits, we choose the prior uniform in the coupling, $\pi(|g_{a\gamma\gamma}|) = {\rm const}$, over the range of couplings probed by the search, which extends well beyond the resulting limits so that the result does not depend on its upper end. Since the signal depends only on $g_{a\gamma\gamma}^2$, the data constrain only $|g_{a\gamma\gamma}|$. By Bayes' theorem, the posterior probability density of the coupling is then the likelihood normalized over all couplings,
\begin{equation}
    P(|g_{a\gamma\gamma}| \mid \hat A_i) = \frac{\mathcal{L}_i(|g_{a\gamma\gamma}|)}{\int_0^\infty \mathcal{L}_i(|g_{a\gamma \gamma}'|)\,{\rm d}|g_{a\gamma \gamma}'|},
    \label{eq:posterior}
\end{equation}
and the 95\% credible upper limit $g_{95}$ is the coupling below which the posterior contains 95\% of the probability,
\begin{equation}
    \int_0^{g_{95}} P(|g_{a\gamma\gamma}| \mid \hat A_i)\,{\rm d}|g_{a\gamma\gamma}| = 0.95,
    \label{eq:g95_limit}
\end{equation}
so that $|g_{a\gamma\gamma}| < g_{95}$.

\begin{figure}[htbp]
    \centering
    \includegraphics[width=\linewidth]{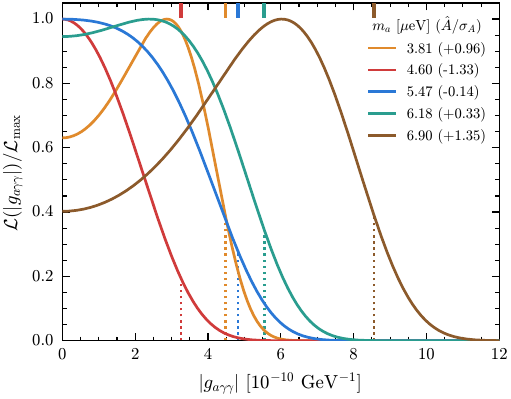}
    \caption{Likelihood of the coupling, normalized to its maximum, for five trial ALP masses, labelled by their fitted amplitude $\hat A/\sigma_A$. With a prior uniform in $|g_{a\gamma\gamma}|$, the posterior is this likelihood normalized over all couplings (Eq.~\eqref{eq:posterior}). The 95\% credible upper limit $g_{95}$ of each mass (Eq.~\eqref{eq:g95_limit}), below which the posterior contains 95\% of the probability, is marked by a dotted line and a tick on the top axis of the same colour: $g_{95} = 4.48$, $3.26$, $4.82$, $5.55$ and $8.57\times10^{-10}\,{\rm GeV}^{-1}$ for $m_a = 3.81$, $4.60$, $5.47$, $6.18$ and $6.90\,\mu{\rm eV}$, respectively. A negative fitted amplitude ($m_a = 4.60$ and $5.47\,\mu{\rm eV}$) indicates an aperture fainter than the background, which cannot be produced by an ALP signal; the likelihood then falls from $g_{a\gamma\gamma} = 0$ and the limit is stronger than the sensitivity. A positive amplitude ($m_a = 3.81$, $6.18$ and $6.90\,\mu{\rm eV}$) gives a maximum likelihood at the coupling that reproduces it and a weaker limit. All five amplitudes are consistent with noise ($|\hat A/\sigma_A| < 1.4$).}
    \label{fig:profile_likelihood}
\end{figure}

\begin{figure*}[htbp]
    \centering 
    \includegraphics[width=\linewidth]{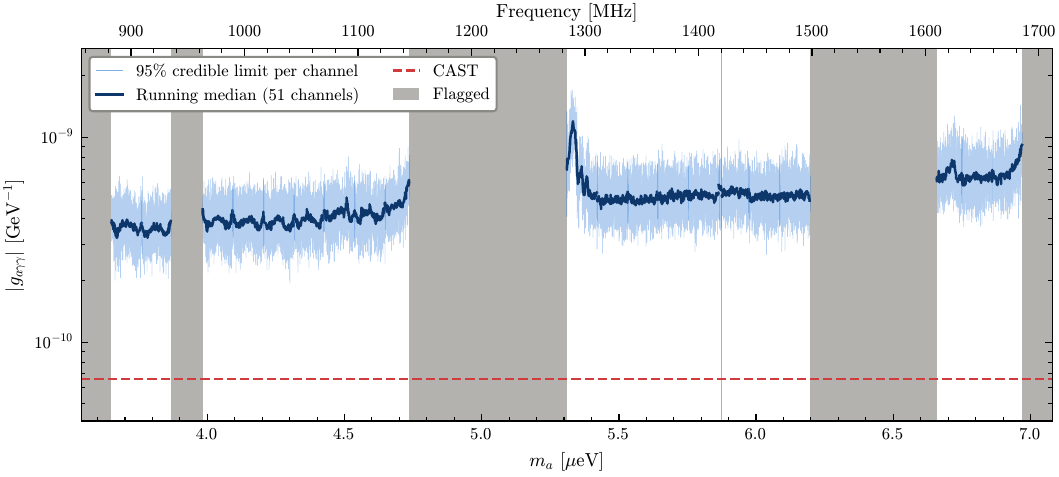} 
    \caption{95\% credible upper limits on the ALP--photon coupling $|g_{a\gamma\gamma}|$ as a function of ALP mass $m_a$, derived from MeerKAT observations of the dSph galaxy RetII. The thin, light blue line shows the limit in each channel and the thick, dark blue line its 51-channel running median. Grey bands mark flagged frequency ranges. The corresponding observing frequency is shown on the top axis. For comparison, the dashed red line indicates the broadband constraint from CAST~\cite{CAST:2017uph}.}
    \label{fig:limits} 
\end{figure*}

\section{Results} \label{sec:results}

Fig.~\ref{fig:full_spectrum} shows the spectrum of RetII after aperture photometry (Sec.~\ref{subsec:photometry}) and the spectral matched filter (Sec.~\ref{sec:likelihood}). Of the remaining $19{,}951$ channels, between $882$ and $1685\,{\rm MHz}$ ($3.65 \leq m_a \leq 6.97\,\mu{\rm eV}$), none deviate by more than $5\sigma$ and $62$ deviate by more than $3\sigma$, consistent with the $54$ expected for Gaussian noise; the distribution of $\hat A_i/\sigma_{A,i}$ follows a unit Gaussian, and we find no statistically significant excess.

In the absence of a detection, we place 95\% credible upper limits on $|g_{a\gamma\gamma}|$ in each unflagged channel using Eq.~\eqref{eq:g95_limit}. Fig.~\ref{fig:profile_likelihood} shows the likelihood and resulting limit for five representative trial masses, one in each unflagged part of the band; for example, at $m_a = 5.47\,\mu{\rm eV}$ the posterior contains 95\% of its probability below $g_{95} = 4.82\times10^{-10}\,{\rm GeV}^{-1}$. The limits for all unflagged channels are shown in Fig.~\ref{fig:limits}. They are strongest at the lowest masses, with a median of $|g_{a\gamma\gamma}| < 3.6\times10^{-10}\,{\rm GeV}^{-1}$ over $3.65$--$3.86\,\mu{\rm eV}$, and the median over all unflagged channels is $|g_{a\gamma\gamma}| < 4.76\times10^{-10}\,{\rm GeV}^{-1}$.

These limits assume that the signal originates from the MWDs alone. Neutron stars, the other compact remnants considered in such searches, are neglected, as at the current age of this dSph the NS surface plasma frequency has fallen below the ALP masses probed at L-band for models with a decaying magnetic field, resulting in the resonance radius located inside the star (Appendix~\ref{app:NvM}). Any contribution from a possible neutron star that has retained a sufficiently strong field and spin would only add to the predicted signal, so neglecting it is conservative.

The sensitivity of this search is governed by two competing factors, namely the instrumental noise floor, which sets the minimum detectable flux, and the theoretical signal strength predicted by the MWD population model, which determines how efficiently that flux constraint translates into a bound on the coupling. At the observational level, the median uncertainty of the fitted line amplitude across the unflagged channels is $\sigma_A \approx 8.2\times10^{2}\,{\rm Jy\,sr^{-1}}$. It is set by the noise of the background-subtracted aperture intensity in each channel, specifically the thermal noise of the MeerKAT array over the total integration time averaged over the independent beams within the aperture and background region.

For the theoretical model, the predicted flux density $S_{\rm ref}$ at the reference coupling $g_{\rm ref}=10^{-10}\,{\rm GeV}^{-1}$ decreases with frequency, from $7.63\times10^{-4}\,{\rm Jy}$ at $3.65\,\mu{\rm eV}$ to $4.86\times10^{-4}\,{\rm Jy}$ at $6.97\,\mu{\rm eV}$, reflecting the fact that lower-mass ALPs convert farther from the star, over a larger area of the corona. The noise, on the other hand, rises with frequency: the noise per beam is roughly constant across the band, but the synthesized beam shrinks, so the noise in intensity grows, and $\sigma_A$ increases between the ends of the band approximately in proportion to frequency. Our limits therefore weaken towards higher ALP masses, from a median of $3.6\times10^{-10}$ to $6.6\times10^{-10}\,{\rm GeV}^{-1}$.

The overall level of the limits, a few times $10^{-10}\,{\rm GeV}^{-1}$, is set principally by the assumed coronal temperature distribution and the mean squared field strength $\langle B_0^2\rangle$ of the MWD population within RetII. We compare our derived limits to the CAST bound of $|g_{a\gamma\gamma}| < 6.6 \times 10^{-11}\,{\rm GeV}^{-1}$ \cite{CAST:2017uph}, which covers the entirety of the mass range we probe. Haloscope experiments achieve far greater sensitivity, reaching $g_{a\gamma\gamma} \sim 10^{-15}\,{\rm GeV}^{-1}$, but each excludes only a narrow mass window per tuning; within our band, ADMX~\cite{ADMX1B} and CAPP~\cite{CAPP2020} have excluded parts of the ranges $3.3$--$4.2\,\mu{\rm eV}$ and $6.62$--$6.82\,\mu{\rm eV}$, respectively. CAST is therefore the relevant comparison over the full $3.65$--$6.97\,\mu{\rm eV}$ range probed here in a single observation.

Our limits lie a factor of $\sim 5$--$10$ above the CAST bound, depending on the ALP mass range. This gap reflects the fundamental challenge of radio searches for ALP--photon conversion in astrophysical environments. While the coronae of the MWDs provide the strong magnetic fields needed for conversion, the signal is diluted by the distance to RetII and by the small number of isolated high-field MWDs within the aperture. Moreover, since the signal scales as $g_{a\gamma\gamma}^{2}$, the limit improves only as $g_{95} \propto t_{\rm obs}^{-1/4}$ with integration time, and an order-of-magnitude gain would require $\sim 10^{4}$ times the present integration. Stacking several dSphs follows the same scaling, since combining $N$ comparable targets is equivalent to an $N$-fold integration time. Substantial gains instead require targets with larger signals, as the limit scales through $g_{95} \propto N_{\rm MWD}^{-1/2}$ with the number of MWDs in the aperture and through $g_{95} \propto D^{1/2}$ with distance, so that a galaxy hosting $\sim 10^{2}$ times more MWDs would improve the limit by an order of magnitude for a target resolved into many synthesized beams. Nevertheless, these results represent the first interferometric constraints on $g_{a\gamma\gamma}$ derived from radio observations of a MWD population in an ultra-faint dSph galaxy.

\section{Conclusions} \label{sec:conclusions}

In this work, we presented a novel search for ALP DM converting into radio frequency photons within the coronae of the MWD population in the ultra-faint dSph galaxy RetII. By utilizing a 6-hour L-band observation ($882$--$1685\,{\rm MHz}$, excluding flagged ranges) from the MeerKAT radio telescope, we probed the ALP mass range of $3.65 \leq m_a \leq 6.97\,\mu{\rm eV}$.

To theoretically determine the expected radio signature, we modeled the population by integrating the single-MWD flux over the distributions of mass, field strength, coronal temperature, orientation and position. We employed a backward ray-tracing algorithm to calculate the expected conversion flux, demonstrating that while the signal from an individual MWD is small, the cumulative flux from the population within the aperture radius of RetII would produce a macroscopic signal detectable above the interferometric noise floor for $|g_{a\gamma\gamma}|\gtrsim(3.6$--$6.6)\times10^{-10}\,{\rm GeV}^{-1}$, depending on the ALP mass, which we exclude.

We calibrated the data with \texttt{CARACal}, imaged every channel at the native spectral resolution, and measured the background-subtracted intensity of RetII in each channel with aperture photometry, followed by a spectral matched filter for the Doppler-broadened line of the MWD population. After flagging known interference, none of the $19{,}951$ remaining channels deviates by more than $5\sigma$, and the filtered spectrum is consistent with Gaussian noise.

In the absence of a detection, we derived 95\% credible upper limits on the ALP--photon coupling constant $|g_{a\gamma\gamma}|$. Our median limit was found to be $|g_{a\gamma\gamma}| < 4.76 \times 10^{-10}\,{\rm GeV}^{-1}$ across the unflagged channels.

While our constraints currently lie above the broadband, model-independent bound set by CAST, radio interferometry offers distinct advantages for this search. A single observation covers a broad mass range continuously, here $3.65 \le m_a \le 6.97\,\mu{\rm eV}$ in six hours, whereas haloscopes scan narrow windows one tuning at a time, and unlike helioscopes the search tests the hypothesis that ALPs constitute the dark matter, with systematics different from those of laboratory experiments. The interferometer measures the source and its background in the same image and channel and removes continuum emission in the visibilities, avoiding the spectral baseline ripples that limit single-dish line searches. A detection could moreover be confirmed in ways not available to a single spectrum: the signal must appear at the same rest frequency in every target, with a line width set by the stellar velocity dispersion and a spatial distribution that follows the product of the stellar and dark matter densities. The sensitivity is set primarily by the coronal temperature and magnetic field distributions of the MWDs and by their number and distance: since the signal-to-noise ratio scales as $g_{a\gamma\gamma}^2 N_{\rm MWD}/D$, closing the present gap to CAST at fixed noise requires a target with $\sim 25$--$100$ times more MWDs per unit distance than RetII. As any deep spectral-line observation of a dark-matter-dominated system at the native resolution can be analysed in the same way, the method can be extended to such targets, and to the deeper observations of the SKA, at little additional cost in observing time.

\acknowledgments
    We would like to acknowledge the Centre for High Performance Computing (CHPC), South Africa, for providing the high-performance computing facilities and technical support necessary for the data reduction, imaging and analysis conducted in this work.
    This work was also supported by the South African Radio Astronomy Observatory (SARAO). The authors also acknowledge the use of data from the MeerKAT radio telescope, operated by SARAO, a facility of the National Research Foundation, an agency of the Department of Science, Technology and Innovation. Y.-Z. Ma acknowledges South Africa Research Chair Initiative (SARChI; Grant No. RCCA250325306198) from South Africa's Department of Science, Technology and Innovation and National Research Foundation (NRF), and other NRF Grants (ERC250324306141, and AUPP250310302114).
    R.~M.~Crocker acknowledges support from the Australian Research Council through award DP260100433 to Prof.~Mark Krumholz at the Australian National University.

\appendix
\raggedbottom
\section{Neutron Stars vs. Magnetic White Dwarfs} \label{app:NvM}

Resonant conversion of ALP DM to photons occurs where the ALP mass equals the plasma frequency, $m_a \approx \omega_{\rm p}(r)$. The plasma frequency of a neutron star follows from the Goldreich--Julian density,
\begin{equation}
    \omega_{\rm p}(r)=\sqrt{\frac{4\pi \alpha n_{\rm e}(r)}{m_{\rm e}}}\approx\sqrt{\frac{4\pi \alpha}{m_{\rm e}}\, \bigg|\frac{2\,\mathbf{\Omega}\cdot \mathbf{B}(r)}{e}\bigg|},
\end{equation}
where the electron density $n_{\rm e}$ scales with the magnetic field $\mathbf{B}(r)$ and the angular velocity of the star, $\Omega=2\pi/P$ for the spin period $P$. For a dipole field,
\begin{equation}
    B(r)=B_{0} \bigg(\frac{R_{\rm NS}}{r} \bigg)^{3},
\end{equation}
where $R_{\rm NS}$ is the radius of the star, the plasma frequency falls with radius as
\begin{equation}
    \omega_{\rm p}(r)=\omega_{\rm p,0}\bigg( \frac{R_{\rm NS}}{r} \bigg)^{3/2},
\end{equation}
where $\omega_{\rm p,0}$ is the plasma frequency at the surface of the neutron star~\cite{Hook:2018iia},
\begin{equation}
    \omega_{\rm p,0}\approx 6.9\times10^{-5}\,{\rm eV}\, \bigg( \frac{B_{0}}{10^{14}\,{\rm G}} \bigg)^{1/2}\bigg( \frac{1\,{\rm s}}{P}\bigg)^{1/2}.
\end{equation}
The conversion radius is then
\begin{equation}
    r_{\rm c}=R_{\rm NS}\bigg( \frac{\omega_{\rm p,0}}{m_{a}}\bigg)^{2/3}.
\end{equation}

The stars of RetII are roughly $12\,{\rm Gyr}$ old~\cite{Simon_2023}, so whether its neutron stars convert ALPs in our band depends on how their fields and spins evolve. We follow the models of \citeauthor{Safdi:2018oeu}~\cite{Safdi:2018oeu}. The field decays through ambipolar diffusion in the core and through Hall drift and Ohmic dissipation in the crust,
\begin{equation}
    \frac{{\rm d}B}{{\rm d}t} = -B\left[\frac{1}{\tau_{\rm ohm}} + \left(\frac{B}{B_0}\right)^{2}\frac{1}{\tau_{\rm ambip}}\right],
    \label{eq:ns_decay}
\end{equation}
with the timescales
\begin{align}
    \tau_{\rm ohm} &= \frac{1.8\,{\rm Gyr}}{Q_{\rm imp}}\,, \nonumber\\
    \tau_{\rm ambip} &= 3\,{\rm Gyr}\left(\frac{t}{10^{6}\,{\rm yr}}\right)^{-1/3}\left(\frac{B_0}{10^{12}\,{\rm G}}\right)^{-2},
    \label{eq:ns_timescales}
\end{align}
where $B_0$ is the field at birth, $Q_{\rm imp}$ is the impurity parameter of the crust, which ranges over $10^{-3}$--$10$, and the time dependence of $\tau_{\rm ambip}$ follows from the cooling of the core. While the star is an active pulsar, its spin period $P$ grows from its birth value $P_0$ as
\begin{equation}
    P\,\frac{{\rm d}P}{{\rm d}t} \approx 6.7\times10^{-9}\,{\rm s^{2}\,yr^{-1}}\left(\frac{B}{10^{12}\,{\rm G}}\right)^{2},
    \label{eq:ns_spin}
\end{equation}
until it crosses the pulsar death line at $B/P^{2} = 0.34\times10^{12}\,{\rm G\,s^{-2}}$. By then the magnetic and rotation axes are nearly aligned, so the spin-down effectively stops and we hold $P$ constant.

\begin{figure}[htbp]
    \centering
    \includegraphics[width=\linewidth]{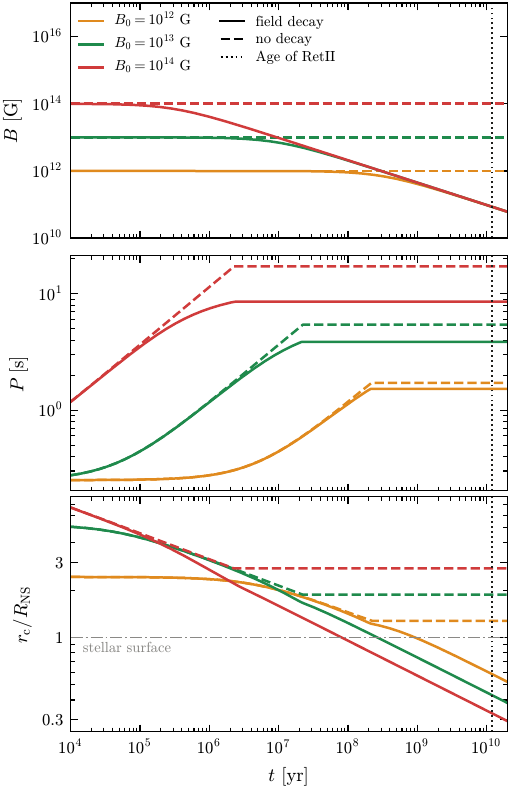}
    \caption{
    Evolution of an isolated neutron star for a range of birth field strengths $B_0$, with field decay (solid, Eqs.~\eqref{eq:ns_decay}--\eqref{eq:ns_timescales}) and without (dashed). \textbf{Top:} magnetic field. \textbf{Middle:} spin period (Eq.~\eqref{eq:ns_spin}), constant once the star crosses the pulsar death line. \textbf{Bottom:} conversion radius in units of the stellar radius at the lowest ALP mass of our band, $m_a = 3.65\,\mu{\rm eV}$, which gives the largest $r_{\rm c}$; converted flux escapes only above the stellar surface (dash-dotted). With field decay the resonance falls inside the star within $\sim1\,{\rm Gyr}$, well before the age of RetII (dotted).}
    \label{fig:ns_charact}
\end{figure}

Fig.~\ref{fig:ns_charact} shows the solutions for $P_0 = 0.25\,{\rm s}$ and $Q_{\rm imp} = 10^{-3}$, the slowest crustal decay, together with the case of no field decay. With decay, the field falls below $10^{11}\,{\rm G}$ at the age of RetII. For $B_0 = 10^{12}$--$10^{14}\,{\rm G}$ this gives $\omega_{\rm p,0} \approx 0.7$--$1.6\,\mu{\rm eV}$, which is below our band, so the resonance lies inside the star and no converted flux escapes. If the field does not decay, the resonance remains outside most neutron stars and they could contribute. The evolution of the field over such long times is not settled~\cite{Safdi:2018oeu}, so this case cannot be excluded. We neglect neutron stars throughout, since any contribution from them would add to the predicted signal, and thus this choice is conservative.

In contrast to the rotation-driven Goldreich--Julian density of a neutron star, the corona of a MWD is a static, fully ionized hydrogen plasma with the barometric profile of Sec.~\ref{sub:individualMWD},
\begin{equation}
    \begin{split}
        \omega_{\rm p}(r) &= \sqrt{\frac{4\pi \alpha\, n_{\rm e0}}{m_{\rm e}}\exp\left(\frac{R_{\rm WD} - r}{H_{\rm cor}}\right)} \\
        &= \omega_{\rm p,0} \exp\left(\frac{R_{\rm WD} - r}{2 H_{\rm cor}}\right),
    \end{split}
\end{equation}
where $\omega_{\rm p,0}$ is the plasma frequency at the coronal base. For $n_{\rm e0} = 4.4 \times 10^{11}\,{\rm cm}^{-3}$, $\omega_{\rm p,0} \approx 24.6\,\mu{\rm eV}$, and the conversion radius is
\begin{equation}
    r_{\rm c} = R_{\rm WD} + 2 H_{\rm cor} \ln\left( \frac{\omega_{\rm p,0}}{m_{a}}\right).
\end{equation}
For $m_a \sim 5\,\mu{\rm eV}$, $\ln(24.6 / 5) \approx 1.59$, so that $r_{\rm c} \approx R_{\rm WD} + 3.19\,H_{\rm cor}$. Since $\omega_{\rm p,0} > m_a$ throughout our band, the resonance always lies outside the star, in the low-density corona, from which the converted photons escape.

\section{Variance of the background-subtracted intensity} \label{app:var}

Let $X_k$ ($k = 1,\ldots,N_{\rm in}$) and $Y_l$ ($l = 1,\ldots,N_{\rm out}$) be the intensities of the independent beams in the aperture and in the background region of one channel. The aperture contains the line, of mean intensity $I^{\rm theo}$, on top of a uniform background $b$ and noise, $X_k = I^{\rm theo} + b + n_k$, while $Y_l = b + m_l$, where the noise terms $n_k$ and $m_l$ have zero mean and variances $\sigma_x^2$ and $\sigma_y^2$; the small part of the signal in the background region is accounted for through $\kappa$ (Eq.~\eqref{eq:kappa}) and does not affect the variance. With $\bar X$ and $\bar Y$ the two means, the residual of the measured intensity is
\begin{eqnarray}
    I^{\rm obs} - I^{\rm theo} &=&  \bar X - \bar Y - I^{\rm theo} \nonumber \\
    &=& \frac{1}{N_{\rm in}}\sum_{k} n_k - \frac{1}{N_{\rm out}}\sum_{l} m_l ,
\end{eqnarray}
in which the background $b$ cancels. The noise is uncorrelated between different beams, and the two regions do not overlap, so all covariances vanish and
\begin{equation}
    {\rm Var}\big(I^{\rm obs} - I^{\rm theo}\big) = \frac{\sigma_x^2}{N_{\rm in}} + \frac{\sigma_y^2}{N_{\rm out}} .
\end{equation}
The channel images are not corrected for the primary beam, so the noise is uniform across the field; its measured scatter differs by less than $5\%$ between the aperture and the edges of the image, and we set $\sigma_x = \sigma_y$. Since the signal in the background region is far below the noise per beam, the scatter of the background region estimates this noise, $\sigma_y \simeq \hat\sigma_{\rm out}$, which gives Eq.~\eqref{eq:sigma_spatial}.

\section{Profiling the spectral baseline} \label{app:profile}

Here we derive Eqs.~\eqref{eq:chi2_filtered} and \eqref{eq:A_hat} from Eq.~\eqref{eq:chi2_i}. For a trial ALP mass whose line is centred on channel $i$, the fit window comprises the channels $i+x$ with offsets $x=-7,\dots,7$. In channel $i+x$, $I^{\rm obs}_{i+x}$ is the background-subtracted intensity of Eq.~\eqref{eq:Iobs_def} and $\sigma_{i+x}$ its uncertainty from Eq.~\eqref{eq:sigma_spatial}. The template $p(x)$ is the fraction of the Doppler-broadened line that falls in offset $x$, with $\sum_x p(x) = 1$, and $A \equiv A^{\rm theo}$ is the amplitude the whole line would have in a single channel, so that the line contributes $A\,p(x)$ to channel $i+x$. All sums run over the unflagged channels of the window. Before minimization over $b_i$,
\begin{equation}
    \chi^2_i(A, b_i) = \sum_x \frac{\big[I^{\rm obs}_{i+x} - b_i - A\,p(x)\big]^2}{\sigma_{i+x}^{2}} .
\end{equation}
For a fixed $A$, setting $\partial\chi^2_i/\partial b_i =0$ and solving for $b_{i}$ reduces to the best-fit $\hat b_i = \bar I - A\,\bar p$, where
\begin{equation}
    \bar I = \frac{\sum_x I^{\rm obs}_{i+x}/\sigma_{i+x}^{2}}{\sum_x 1/\sigma_{i+x}^{2}}, \qquad \bar p = \frac{\sum_x p(x)/\sigma_{i+x}^{2}}{\sum_x 1/\sigma_{i+x}^{2}}
    \label{eq:app_means}
\end{equation}
are the inverse-variance-weighted means over the window. Also, $\partial^2\chi^2_i/\partial b_i^2 = 2\sum_x 1/\sigma_{i+x}^{2} > 0$, hence $\hat{b}_i$ is a minimum. Substituting $\hat{b}_i$, each residual becomes 
\begin{equation}
    \begin{split}
      I^{\rm obs}_{i+x} - \hat b_i - A\,p(x) &=  I^{\rm obs}_{i+x} - \bar I -A\,p(x) + A\, \bar{p}\\
      &=\tilde I_{i+x} - A\,\tilde p(x),
    \end{split}
\end{equation}
with $\tilde I_{i+x} = I^{\rm obs}_{i+x} - \bar I$ and $\tilde p(x) = p(x) - \bar p$, so that
\begin{equation}
    \chi^2_i(A) = \sum_x \frac{\big[\tilde I_{i+x} - A\,\tilde p(x)\big]^2}{\sigma_{i+x}^{2}} .
    \label{eq:chi2_profiled}
\end{equation}
Profiling the baseline is therefore equivalent to removing the weighted means from the data and the template. By the definition of the weighted means in Eq.~\eqref{eq:app_means},
\begin{equation}
    \sum_x \frac{\tilde p(x)}{\sigma_{i+x}^{2}} = 0, \qquad \sum_x \frac{\tilde I_{i+x}}{\sigma_{i+x}^{2}} = 0 .
    \label{eq:zero_sum}
\end{equation}
We then expand the square in Eq.~\eqref{eq:chi2_profiled}:
\begin{equation}
    \chi^2_{i}(A)=\sum_{x}\frac{\tilde{I}^2_{i+x}}{\sigma^2_{i+x}}-2A\sum_{x}\frac{\tilde{I}_{i+x}\,\tilde{p}(x)}{\sigma^2_{i+x}}+A^{2}\sum_{x}\frac{\tilde{p}(x)^{2}}{\sigma^2_{i+x}},
\end{equation}
which can be simplified by defining
\begin{equation}
    S = \sum_x \frac{\tilde p(x)^2}{\sigma_{i+x}^2}, \quad  T = \sum_x \frac{\tilde p(x)\,\tilde I_{i+x}}{\sigma_{i+x}^2}, \quad K=\sum_x \frac{\tilde{I}^{2}_{i+x}}{\sigma^{2}_{i+x}},
\end{equation}
and then completing the square for the terms depending on $A$:
\begin{eqnarray}
        \chi^2_i(A) &=& S\bigg(A^2 - \frac{2A\,T}{S}+\frac{K}{S}\bigg)\nonumber \\
        &=& S\bigg[ \bigg(A-\frac{T}{S}\bigg)^2 - \frac{T^2}{S^2} +\frac{K}{S}\bigg] \nonumber \\
        &=& S\bigg(A-\frac{T}{S}\bigg)^2 +\bigg(K-\frac{T^2}{S} \bigg) \nonumber \\
        &=& \frac{(A-T/S)^2}{\left(S^{-1/2}\right)^{2}}+\bigg(K-\frac{T^2}{S} \bigg).
    \label{eq:app_chi2}
\end{eqnarray}
By defining the best-fit line amplitude $\hat{A}_i=T/S$ and its variance $\sigma^2_{A,i}=S^{-1}$, or more explicitly
\begin{equation}
    \hat{A}_i=\frac{\sum_{x}\tilde{p}(x)\,\tilde{I}_{i+x}/\sigma^{2}_{i+x}}{\sum_{x}\tilde{p}(x)^2/\sigma^2_{i+x}}, \quad \sigma^2_{A,i}=\bigg[\sum_{x}\frac{\tilde{p}(x)^2}{\sigma^{2}_{i+x}} \bigg]^{-1},
\end{equation}
Eq.~\eqref{eq:app_chi2} becomes 
\begin{eqnarray}
    \chi^2_i(A) &=& \frac{(\hat{A}_{i}-A)^{2}}{\sigma^{2}_{A,i}}+\chi^{2}_{i\rm ,min},
\end{eqnarray}
where
\begin{equation}
    \chi^2_{i,\rm min} = \sum_x \frac{\tilde I_{i+x}^2}{\sigma_{i+x}^{2}} - \frac{\hat{A}^2_i}{\sigma^2_{A,i}},
\end{equation}
which finally results in Eq.~\eqref{eq:chi2_filtered}.
No approximation is involved, since $\chi^2_i$ is quadratic in $A$. By Eq.~\eqref{eq:zero_sum},
\begin{equation}
    \begin{split}
        T &= \sum_x \frac{\tilde p(x)\,\tilde I_{i+x}}{\sigma_{i+x}^2}, \\
        &= \sum_x \frac{\tilde p(x)\,(I_{i+x} -\bar{I})}{\sigma_{i+x}^2}, \\
        &= \sum_x \frac{\tilde p(x)\,I_{i+x}}{\sigma_{i+x}^2} - \bar{I}\sum_x \frac{\tilde p(x)}{\sigma_{i+x}^2}, \\
        &= \sum_x \frac{\tilde p(x)\,I_{i+x}}{\sigma_{i+x}^2},
    \end{split}
\end{equation}
so $\tilde I_{i+x}$ may be replaced by $I^{\rm obs}_{i+x}$, which gives Eq.~\eqref{eq:A_hat}. This is the same reason a constant offset $\delta$ added to every channel would contribute $\delta\sum_x \tilde p(x)/\sigma_{i+x}^2 = 0$ to $\hat A_i$. Technically, one could instead replace $\tilde{p}(x)$ by $p(x)$ while keeping $\tilde{I}_{i+x}$, but not both, since this would leave the non-zero term $\bar{p}\,\bar{I} \sum_{x} 1/\sigma^2_{i+x}$. Physically, this term is the overlap between the flat part of the data, $\bar{I}$, and the flat part of the template $\bar{p}$. Since $p(x)$ is the fraction of the line in each channel, it is positive everywhere and its mean $\bar{p}$ does not vanish, so a flat offset in the data would overlap with this term. The baseline therefore leaks into the line amplitude only if both factors are replaced by their raw versions, which we avoid.

\bibliography{bibliography_clean}

\begin{thebibliography}{78}%
\makeatletter
\providecommand \@ifxundefined [1]{%
 \@ifx{#1\undefined}
}%
\providecommand \@ifnum [1]{%
 \ifnum #1\expandafter \@firstoftwo
 \else \expandafter \@secondoftwo
 \fi
}%
\providecommand \@ifx [1]{%
 \ifx #1\expandafter \@firstoftwo
 \else \expandafter \@secondoftwo
 \fi
}%
\providecommand \natexlab [1]{#1}%
\providecommand \enquote  [1]{``#1''}%
\providecommand \bibnamefont  [1]{#1}%
\providecommand \bibfnamefont [1]{#1}%
\providecommand \citenamefont [1]{#1}%
\providecommand \href@noop [0]{\@secondoftwo}%
\providecommand \href [0]{\begingroup \@sanitize@url \@href}%
\providecommand \@href[1]{\@@startlink{#1}\@@href}%
\providecommand \@@href[1]{\endgroup#1\@@endlink}%
\providecommand \@sanitize@url [0]{\catcode `\\12\catcode `\$12\catcode
  `\&12\catcode `\#12\catcode `\^12\catcode `\_12\catcode `\%12\relax}%
\providecommand \@@startlink[1]{}%
\providecommand \@@endlink[0]{}%
\providecommand \url  [0]{\begingroup\@sanitize@url \@url }%
\providecommand \@url [1]{\endgroup\@href {#1}{\urlprefix }}%
\providecommand \urlprefix  [0]{URL }%
\providecommand \Eprint [0]{\href }%
\providecommand \doibase [0]{https://doi.org/}%
\providecommand \selectlanguage [0]{\@gobble}%
\providecommand \bibinfo  [0]{\@secondoftwo}%
\providecommand \bibfield  [0]{\@secondoftwo}%
\providecommand \translation [1]{[#1]}%
\providecommand \BibitemOpen [0]{}%
\providecommand \bibitemStop [0]{}%
\providecommand \bibitemNoStop [0]{.\EOS\space}%
\providecommand \EOS [0]{\spacefactor3000\relax}%
\providecommand \BibitemShut  [1]{\csname bibitem#1\endcsname}%
\let\auto@bib@innerbib\@empty
\bibitem [{\citenamefont {Aghanim}\ \emph {et~al.}(2020)\citenamefont {Aghanim}
  \emph {et~al.}}]{Planck:2018vyg}%
  \BibitemOpen
  \bibfield  {author} {\bibinfo {author} {\bibfnamefont {N.}~\bibnamefont
  {Aghanim}} \emph {et~al.} (\bibinfo {collaboration} {Planck}),\ }\href
  {https://doi.org/10.1051/0004-6361/201833910} {\bibfield  {journal} {\bibinfo
   {journal} {Astron. Astrophys.}\ }\textbf {\bibinfo {volume} {641}},\
  \bibinfo {pages} {A6} (\bibinfo {year} {2020})},\ \bibinfo {note} {[Erratum:
  Astron.Astrophys. 652, C4 (2021)]},\ \Eprint
  {https://arxiv.org/abs/1807.06209} {arXiv:1807.06209 [astro-ph.CO]}
  \BibitemShut {NoStop}%
\bibitem [{\citenamefont {Blumenthal}\ \emph {et~al.}(1984)\citenamefont
  {Blumenthal}, \citenamefont {Faber}, \citenamefont {Primack},\ and\
  \citenamefont {Rees}}]{Blumenthal:1984bp}%
  \BibitemOpen
  \bibfield  {author} {\bibinfo {author} {\bibfnamefont {G.~R.}\ \bibnamefont
  {Blumenthal}}, \bibinfo {author} {\bibfnamefont {S.~M.}\ \bibnamefont
  {Faber}}, \bibinfo {author} {\bibfnamefont {J.~R.}\ \bibnamefont {Primack}},\
  and\ \bibinfo {author} {\bibfnamefont {M.~J.}\ \bibnamefont {Rees}},\ }\href
  {https://doi.org/10.1038/311517a0} {\bibfield  {journal} {\bibinfo  {journal}
  {Nature}\ }\textbf {\bibinfo {volume} {311}},\ \bibinfo {pages} {517}
  (\bibinfo {year} {1984})}\BibitemShut {NoStop}%
\bibitem [{\citenamefont {Ringwald}(2012)}]{Ringwald:2012hr}%
  \BibitemOpen
  \bibfield  {author} {\bibinfo {author} {\bibfnamefont {A.}~\bibnamefont
  {Ringwald}},\ }\href {https://doi.org/10.1016/j.dark.2012.10.008} {\bibfield
  {journal} {\bibinfo  {journal} {Phys. Dark Univ.}\ }\textbf {\bibinfo
  {volume} {1}},\ \bibinfo {pages} {116} (\bibinfo {year} {2012})},\ \Eprint
  {https://arxiv.org/abs/1210.5081} {arXiv:1210.5081 [hep-ph]} \BibitemShut
  {NoStop}%
\bibitem [{\citenamefont {Arias}\ \emph {et~al.}(2012)\citenamefont {Arias},
  \citenamefont {Cadamuro}, \citenamefont {Goodsell}, \citenamefont {Jaeckel},
  \citenamefont {Redondo},\ and\ \citenamefont {Ringwald}}]{Arias:2012az}%
  \BibitemOpen
  \bibfield  {author} {\bibinfo {author} {\bibfnamefont {P.}~\bibnamefont
  {Arias}}, \bibinfo {author} {\bibfnamefont {D.}~\bibnamefont {Cadamuro}},
  \bibinfo {author} {\bibfnamefont {M.}~\bibnamefont {Goodsell}}, \bibinfo
  {author} {\bibfnamefont {J.}~\bibnamefont {Jaeckel}}, \bibinfo {author}
  {\bibfnamefont {J.}~\bibnamefont {Redondo}},\ and\ \bibinfo {author}
  {\bibfnamefont {A.}~\bibnamefont {Ringwald}},\ }\href
  {https://doi.org/10.1088/1475-7516/2012/06/013} {\bibfield  {journal}
  {\bibinfo  {journal} {J. Cosmol. Astropart. Phys.}\ }\textbf {\bibinfo
  {volume} {06}}\bibfield  {number} {\bibinfo  {number} { (6)},\ \bibinfo
  {pages} {013}},\ }\Eprint {https://arxiv.org/abs/1201.5902} {arXiv:1201.5902
  [hep-ph]} \BibitemShut {NoStop}%
\bibitem [{\citenamefont {Marsh}(2016)}]{Marsh:2015xka}%
  \BibitemOpen
  \bibfield  {author} {\bibinfo {author} {\bibfnamefont {D.~J.~E.}\
  \bibnamefont {Marsh}},\ }\href
  {https://doi.org/10.1016/j.physrep.2016.06.005} {\bibfield  {journal}
  {\bibinfo  {journal} {Phys. Rep.}\ }\textbf {\bibinfo {volume} {643}},\
  \bibinfo {pages} {1} (\bibinfo {year} {2016})},\ \Eprint
  {https://arxiv.org/abs/1510.07633} {arXiv:1510.07633 [astro-ph.CO]}
  \BibitemShut {NoStop}%
\bibitem [{\citenamefont {Irastorza}\ and\ \citenamefont
  {Redondo}(2018)}]{Irastorza:2018dyq}%
  \BibitemOpen
  \bibfield  {author} {\bibinfo {author} {\bibfnamefont {I.~G.}\ \bibnamefont
  {Irastorza}}\ and\ \bibinfo {author} {\bibfnamefont {J.}~\bibnamefont
  {Redondo}},\ }\href {https://doi.org/10.1016/j.ppnp.2018.05.003} {\bibfield
  {journal} {\bibinfo  {journal} {Prog. Part. Nucl. Phys.}\ }\textbf {\bibinfo
  {volume} {102}},\ \bibinfo {pages} {89} (\bibinfo {year} {2018})},\ \Eprint
  {https://arxiv.org/abs/1801.08127} {arXiv:1801.08127 [hep-ph]} \BibitemShut
  {NoStop}%
\bibitem [{\citenamefont {Co}\ \emph {et~al.}(2021)\citenamefont {Co},
  \citenamefont {Hall},\ and\ \citenamefont {Harigaya}}]{Co:2020xlh}%
  \BibitemOpen
  \bibfield  {author} {\bibinfo {author} {\bibfnamefont {R.~T.}\ \bibnamefont
  {Co}}, \bibinfo {author} {\bibfnamefont {L.~J.}\ \bibnamefont {Hall}},\ and\
  \bibinfo {author} {\bibfnamefont {K.}~\bibnamefont {Harigaya}},\ }\href
  {https://doi.org/10.1007/JHEP01(2021)172} {\bibfield  {journal} {\bibinfo
  {journal} {J. High Energy Phys.}\ }\textbf {\bibinfo {volume} {01}}\bibfield
  {number} {\bibinfo  {number} { (1)},\ \bibinfo {pages} {172}},\ }\Eprint
  {https://arxiv.org/abs/2006.04809} {arXiv:2006.04809 [hep-ph]} \BibitemShut
  {NoStop}%
\bibitem [{\citenamefont {Preskill}\ \emph {et~al.}(1983)\citenamefont
  {Preskill}, \citenamefont {Wise},\ and\ \citenamefont
  {Wilczek}}]{Preskill:1982cy}%
  \BibitemOpen
  \bibfield  {author} {\bibinfo {author} {\bibfnamefont {J.}~\bibnamefont
  {Preskill}}, \bibinfo {author} {\bibfnamefont {M.~B.}\ \bibnamefont {Wise}},\
  and\ \bibinfo {author} {\bibfnamefont {F.}~\bibnamefont {Wilczek}},\ }\href
  {https://doi.org/10.1016/0370-2693(83)90637-8} {\bibfield  {journal}
  {\bibinfo  {journal} {Phys. Lett. B}\ }\textbf {\bibinfo {volume} {120}},\
  \bibinfo {pages} {127} (\bibinfo {year} {1983})}\BibitemShut {NoStop}%
\bibitem [{\citenamefont {Abbott}\ and\ \citenamefont
  {Sikivie}(1983)}]{Abbott:1982af}%
  \BibitemOpen
  \bibfield  {author} {\bibinfo {author} {\bibfnamefont {L.~F.}\ \bibnamefont
  {Abbott}}\ and\ \bibinfo {author} {\bibfnamefont {P.}~\bibnamefont
  {Sikivie}},\ }\href {https://doi.org/10.1016/0370-2693(83)90638-X} {\bibfield
   {journal} {\bibinfo  {journal} {Phys. Lett. B}\ }\textbf {\bibinfo {volume}
  {120}},\ \bibinfo {pages} {133} (\bibinfo {year} {1983})}\BibitemShut
  {NoStop}%
\bibitem [{\citenamefont {Dine}\ and\ \citenamefont
  {Fischler}(1983)}]{Dine:1982ah}%
  \BibitemOpen
  \bibfield  {author} {\bibinfo {author} {\bibfnamefont {M.}~\bibnamefont
  {Dine}}\ and\ \bibinfo {author} {\bibfnamefont {W.}~\bibnamefont
  {Fischler}},\ }\href {https://doi.org/10.1016/0370-2693(83)90639-1}
  {\bibfield  {journal} {\bibinfo  {journal} {Phys. Lett. B}\ }\textbf
  {\bibinfo {volume} {120}},\ \bibinfo {pages} {137} (\bibinfo {year}
  {1983})}\BibitemShut {NoStop}%
\bibitem [{\citenamefont {Adams}\ \emph {et~al.}(2022)\citenamefont {Adams}
  \emph {et~al.}}]{Adams:2022pbo}%
  \BibitemOpen
  \bibfield  {author} {\bibinfo {author} {\bibfnamefont {C.~B.}\ \bibnamefont
  {Adams}} \emph {et~al.},\ }in\ \href@noop {} {\emph {\bibinfo {booktitle}
  {{2022 Snowmass Summer Study}}}}\ (\bibinfo {year} {2022})\ \Eprint
  {https://arxiv.org/abs/2203.14923} {arXiv:2203.14923 [hep-ex]} \BibitemShut
  {NoStop}%
\bibitem [{\citenamefont {Irastorza}(2022)}]{Irastorza:2021tdu}%
  \BibitemOpen
  \bibfield  {author} {\bibinfo {author} {\bibfnamefont {I.~G.}\ \bibnamefont
  {Irastorza}},\ }\href {https://doi.org/10.21468/SciPostPhysLectNotes.45}
  {\bibfield  {journal} {\bibinfo  {journal} {SciPost Phys. Lect. Notes}\
  }\textbf {\bibinfo {volume} {45}},\ \bibinfo {pages} {1} (\bibinfo {year}
  {2022})},\ \Eprint {https://arxiv.org/abs/2109.07376} {arXiv:2109.07376
  [hep-ph]} \BibitemShut {NoStop}%
\bibitem [{\citenamefont {B\"ahre}\ \emph {et~al.}(2013)\citenamefont {B\"ahre}
  \emph {et~al.}}]{Bahre:2013ywa}%
  \BibitemOpen
  \bibfield  {author} {\bibinfo {author} {\bibfnamefont {R.}~\bibnamefont
  {B\"ahre}} \emph {et~al.},\ }\href
  {https://doi.org/10.1088/1748-0221/8/09/T09001} {\bibfield  {journal}
  {\bibinfo  {journal} {J. Instrum.}\ }\textbf {\bibinfo {volume} {8}}\bibfield
   {number} {\bibinfo  {number} { (9)},\ \bibinfo {pages} {T09001}},\ }\Eprint
  {https://arxiv.org/abs/1302.5647} {arXiv:1302.5647 [physics.ins-det]}
  \BibitemShut {NoStop}%
\bibitem [{\citenamefont {Braine}\ \emph {et~al.}(2020)\citenamefont {Braine}
  \emph {et~al.}}]{ADMX:2019uok}%
  \BibitemOpen
  \bibfield  {author} {\bibinfo {author} {\bibfnamefont {T.}~\bibnamefont
  {Braine}} \emph {et~al.} (\bibinfo {collaboration} {ADMX}),\ }\href
  {https://doi.org/10.1103/PhysRevLett.124.101303} {\bibfield  {journal}
  {\bibinfo  {journal} {Phys. Rev. Lett.}\ }\textbf {\bibinfo {volume} {124}},\
  \bibinfo {pages} {101303} (\bibinfo {year} {2020})},\ \Eprint
  {https://arxiv.org/abs/1910.08638} {arXiv:1910.08638 [hep-ex]} \BibitemShut
  {NoStop}%
\bibitem [{\citenamefont {Ajello}\ \emph {et~al.}(2016)\citenamefont {Ajello}
  \emph {et~al.}}]{Fermi-LAT:2016nkz}%
  \BibitemOpen
  \bibfield  {author} {\bibinfo {author} {\bibfnamefont {M.}~\bibnamefont
  {Ajello}} \emph {et~al.} (\bibinfo {collaboration} {Fermi-LAT}),\ }\href
  {https://doi.org/10.1103/PhysRevLett.116.161101} {\bibfield  {journal}
  {\bibinfo  {journal} {Phys. Rev. Lett.}\ }\textbf {\bibinfo {volume} {116}},\
  \bibinfo {pages} {161101} (\bibinfo {year} {2016})},\ \Eprint
  {https://arxiv.org/abs/1603.06978} {arXiv:1603.06978 [astro-ph.HE]}
  \BibitemShut {NoStop}%
\bibitem [{\citenamefont {Anastassopoulos}\ \emph {et~al.}(2017)\citenamefont
  {Anastassopoulos} \emph {et~al.}}]{CAST:2017uph}%
  \BibitemOpen
  \bibfield  {author} {\bibinfo {author} {\bibfnamefont {V.}~\bibnamefont
  {Anastassopoulos}} \emph {et~al.} (\bibinfo {collaboration} {CAST}),\ }\href
  {https://doi.org/10.1038/nphys4109} {\bibfield  {journal} {\bibinfo
  {journal} {Nat. Phys.}\ }\textbf {\bibinfo {volume} {13}},\ \bibinfo {pages}
  {584} (\bibinfo {year} {2017})},\ \Eprint {https://arxiv.org/abs/1705.02290}
  {arXiv:1705.02290 [hep-ex]} \BibitemShut {NoStop}%
\bibitem [{\citenamefont {Xia}\ \emph {et~al.}(2019)\citenamefont {Xia},
  \citenamefont {Liang}, \citenamefont {Feng}, \citenamefont {Yuan},
  \citenamefont {Fan},\ and\ \citenamefont {Wu}}]{Xia:2019yud}%
  \BibitemOpen
  \bibfield  {author} {\bibinfo {author} {\bibfnamefont {Z.-Q.}\ \bibnamefont
  {Xia}}, \bibinfo {author} {\bibfnamefont {Y.-F.}\ \bibnamefont {Liang}},
  \bibinfo {author} {\bibfnamefont {L.}~\bibnamefont {Feng}}, \bibinfo {author}
  {\bibfnamefont {Q.}~\bibnamefont {Yuan}}, \bibinfo {author} {\bibfnamefont
  {Y.-Z.}\ \bibnamefont {Fan}},\ and\ \bibinfo {author} {\bibfnamefont
  {J.}~\bibnamefont {Wu}},\ }\href
  {https://doi.org/10.1103/PhysRevD.100.123004} {\bibfield  {journal} {\bibinfo
   {journal} {Phys. Rev. D}\ }\textbf {\bibinfo {volume} {100}},\ \bibinfo
  {pages} {123004} (\bibinfo {year} {2019})},\ \Eprint
  {https://arxiv.org/abs/1911.08096} {arXiv:1911.08096 [astro-ph.HE]}
  \BibitemShut {NoStop}%
\bibitem [{\citenamefont {Li}\ \emph {et~al.}(2021)\citenamefont {Li},
  \citenamefont {Guo}, \citenamefont {Bi}, \citenamefont {Lin},\ and\
  \citenamefont {Yin}}]{Li:2020pcn}%
  \BibitemOpen
  \bibfield  {author} {\bibinfo {author} {\bibfnamefont {H.-J.}\ \bibnamefont
  {Li}}, \bibinfo {author} {\bibfnamefont {J.-G.}\ \bibnamefont {Guo}},
  \bibinfo {author} {\bibfnamefont {X.-J.}\ \bibnamefont {Bi}}, \bibinfo
  {author} {\bibfnamefont {S.-J.}\ \bibnamefont {Lin}},\ and\ \bibinfo {author}
  {\bibfnamefont {P.-F.}\ \bibnamefont {Yin}},\ }\href
  {https://doi.org/10.1103/PhysRevD.103.083003} {\bibfield  {journal} {\bibinfo
   {journal} {Phys. Rev. D}\ }\textbf {\bibinfo {volume} {103}},\ \bibinfo
  {pages} {083003} (\bibinfo {year} {2021})},\ \Eprint
  {https://arxiv.org/abs/2008.09464} {arXiv:2008.09464 [astro-ph.HE]}
  \BibitemShut {NoStop}%
\bibitem [{\citenamefont {Caputo}\ \emph {et~al.}(2019)\citenamefont {Caputo},
  \citenamefont {Regis}, \citenamefont {Taoso},\ and\ \citenamefont
  {Witte}}]{Caputo:2018vmy}%
  \BibitemOpen
  \bibfield  {author} {\bibinfo {author} {\bibfnamefont {A.}~\bibnamefont
  {Caputo}}, \bibinfo {author} {\bibfnamefont {M.}~\bibnamefont {Regis}},
  \bibinfo {author} {\bibfnamefont {M.}~\bibnamefont {Taoso}},\ and\ \bibinfo
  {author} {\bibfnamefont {S.~J.}\ \bibnamefont {Witte}},\ }\href
  {https://doi.org/10.1088/1475-7516/2019/03/027} {\bibfield  {journal}
  {\bibinfo  {journal} {J. Cosmol. Astropart. Phys.}\ }\textbf {\bibinfo
  {volume} {03}}\bibfield  {number} {\bibinfo  {number} { (3)},\ \bibinfo
  {pages} {027}},\ }\Eprint {https://arxiv.org/abs/1811.08436}
  {arXiv:1811.08436 [hep-ph]} \BibitemShut {NoStop}%
\bibitem [{\citenamefont {Caputo}\ \emph {et~al.}(2018)\citenamefont {Caputo},
  \citenamefont {Garay},\ and\ \citenamefont {Witte}}]{Caputo:2018ljp}%
  \BibitemOpen
  \bibfield  {author} {\bibinfo {author} {\bibfnamefont {A.}~\bibnamefont
  {Caputo}}, \bibinfo {author} {\bibfnamefont {C.~P.}\ \bibnamefont {Garay}},\
  and\ \bibinfo {author} {\bibfnamefont {S.~J.}\ \bibnamefont {Witte}},\ }\href
  {https://doi.org/10.1103/PhysRevD.98.083024} {\bibfield  {journal} {\bibinfo
  {journal} {Phys. Rev. D}\ }\textbf {\bibinfo {volume} {98}},\ \bibinfo
  {pages} {083024} (\bibinfo {year} {2018})},\ \bibinfo {note} {[Erratum:
  Phys.Rev.D 99, 089901 (2019)]},\ \Eprint {https://arxiv.org/abs/1805.08780}
  {arXiv:1805.08780 [astro-ph.CO]} \BibitemShut {NoStop}%
\bibitem [{\citenamefont {Guo}\ \emph {et~al.}(2024)\citenamefont {Guo},
  \citenamefont {Xia},\ and\ \citenamefont {Huang}}]{Guo:2024oqo}%
  \BibitemOpen
  \bibfield  {author} {\bibinfo {author} {\bibfnamefont {W.-Q.}\ \bibnamefont
  {Guo}}, \bibinfo {author} {\bibfnamefont {Z.-Q.}\ \bibnamefont {Xia}},\ and\
  \bibinfo {author} {\bibfnamefont {X.}~\bibnamefont {Huang}},\ }\href
  {https://doi.org/10.1016/j.physletb.2024.138631} {\bibfield  {journal}
  {\bibinfo  {journal} {Phys. Lett. B}\ }\textbf {\bibinfo {volume} {852}},\
  \bibinfo {pages} {138631} (\bibinfo {year} {2024})},\ \Eprint
  {https://arxiv.org/abs/2404.04881} {arXiv:2404.04881 [astro-ph.HE]}
  \BibitemShut {NoStop}%
\bibitem [{\citenamefont {Guo}(2026)}]{Guo:2026cre}%
  \BibitemOpen
  \bibfield  {author} {\bibinfo {author} {\bibfnamefont {W.-Q.}\ \bibnamefont
  {Guo}},\ }\href {https://doi.org/10.1016/j.physletb.2026.140521} {\bibfield
  {journal} {\bibinfo  {journal} {Phys. Lett. B}\ }\textbf {\bibinfo {volume}
  {878}},\ \bibinfo {pages} {140521} (\bibinfo {year} {2026})},\ \Eprint
  {https://arxiv.org/abs/2605.05906} {arXiv:2605.05906 [astro-ph.CO]}
  \BibitemShut {NoStop}%
\bibitem [{\citenamefont {Zhou}\ \emph {et~al.}(2022)\citenamefont {Zhou} \emph
  {et~al.}}]{Zhou:2022yxp}%
  \BibitemOpen
  \bibfield  {author} {\bibinfo {author} {\bibfnamefont {Y.-F.}\ \bibnamefont
  {Zhou}} \emph {et~al.},\ }\href {https://doi.org/10.1103/PhysRevD.106.083006}
  {\bibfield  {journal} {\bibinfo  {journal} {Phys. Rev. D}\ }\textbf {\bibinfo
  {volume} {106}},\ \bibinfo {pages} {083006} (\bibinfo {year} {2022})},\
  \Eprint {https://arxiv.org/abs/2209.09695} {arXiv:2209.09695 [astro-ph.CO]}
  \BibitemShut {NoStop}%
\bibitem [{\citenamefont {Hook}\ \emph {et~al.}(2018)\citenamefont {Hook},
  \citenamefont {Kahn}, \citenamefont {Safdi},\ and\ \citenamefont
  {Sun}}]{Hook:2018iia}%
  \BibitemOpen
  \bibfield  {author} {\bibinfo {author} {\bibfnamefont {A.}~\bibnamefont
  {Hook}}, \bibinfo {author} {\bibfnamefont {Y.}~\bibnamefont {Kahn}}, \bibinfo
  {author} {\bibfnamefont {B.~R.}\ \bibnamefont {Safdi}},\ and\ \bibinfo
  {author} {\bibfnamefont {Z.}~\bibnamefont {Sun}},\ }\href
  {https://doi.org/10.1103/PhysRevLett.121.241102} {\bibfield  {journal}
  {\bibinfo  {journal} {Phys. Rev. Lett.}\ }\textbf {\bibinfo {volume} {121}},\
  \bibinfo {pages} {241102} (\bibinfo {year} {2018})},\ \Eprint
  {https://arxiv.org/abs/1804.03145} {arXiv:1804.03145 [hep-ph]} \BibitemShut
  {NoStop}%
\bibitem [{\citenamefont {Safdi}\ \emph {et~al.}(2019)\citenamefont {Safdi},
  \citenamefont {Sun},\ and\ \citenamefont {Chen}}]{Safdi:2018oeu}%
  \BibitemOpen
  \bibfield  {author} {\bibinfo {author} {\bibfnamefont {B.~R.}\ \bibnamefont
  {Safdi}}, \bibinfo {author} {\bibfnamefont {Z.}~\bibnamefont {Sun}},\ and\
  \bibinfo {author} {\bibfnamefont {A.~Y.}\ \bibnamefont {Chen}},\ }\href
  {https://doi.org/10.1103/PhysRevD.99.123021} {\bibfield  {journal} {\bibinfo
  {journal} {Phys. Rev. D}\ }\textbf {\bibinfo {volume} {99}},\ \bibinfo
  {pages} {123021} (\bibinfo {year} {2019})},\ \Eprint
  {https://arxiv.org/abs/1811.01020} {arXiv:1811.01020 [astro-ph.CO]}
  \BibitemShut {NoStop}%
\bibitem [{\citenamefont {Witte}\ \emph {et~al.}(2021)\citenamefont {Witte},
  \citenamefont {Noordhuis}, \citenamefont {Edwards},\ and\ \citenamefont
  {Weniger}}]{Witte:2021arp}%
  \BibitemOpen
  \bibfield  {author} {\bibinfo {author} {\bibfnamefont {S.~J.}\ \bibnamefont
  {Witte}}, \bibinfo {author} {\bibfnamefont {D.}~\bibnamefont {Noordhuis}},
  \bibinfo {author} {\bibfnamefont {T.~D.~P.}\ \bibnamefont {Edwards}},\ and\
  \bibinfo {author} {\bibfnamefont {C.}~\bibnamefont {Weniger}},\ }\href
  {https://doi.org/10.1103/PhysRevD.104.103030} {\bibfield  {journal} {\bibinfo
   {journal} {Phys. Rev. D}\ }\textbf {\bibinfo {volume} {104}},\ \bibinfo
  {pages} {103030} (\bibinfo {year} {2021})},\ \Eprint
  {https://arxiv.org/abs/2104.07670} {arXiv:2104.07670 [hep-ph]} \BibitemShut
  {NoStop}%
\bibitem [{\citenamefont {Battye}\ \emph {et~al.}(2021)\citenamefont {Battye},
  \citenamefont {Garbrecht}, \citenamefont {McDonald},\ and\ \citenamefont
  {Srinivasan}}]{Battye:2021xvt}%
  \BibitemOpen
  \bibfield  {author} {\bibinfo {author} {\bibfnamefont {R.~A.}\ \bibnamefont
  {Battye}}, \bibinfo {author} {\bibfnamefont {B.}~\bibnamefont {Garbrecht}},
  \bibinfo {author} {\bibfnamefont {J.~I.}\ \bibnamefont {McDonald}},\ and\
  \bibinfo {author} {\bibfnamefont {S.}~\bibnamefont {Srinivasan}},\ }\href
  {https://doi.org/10.1007/JHEP09(2021)105} {\bibfield  {journal} {\bibinfo
  {journal} {J. High Energy Phys.}\ }\textbf {\bibinfo {volume} {09}}\bibfield
  {number} {\bibinfo  {number} { (9)},\ \bibinfo {pages} {105}},\ }\Eprint
  {https://arxiv.org/abs/2104.08290} {arXiv:2104.08290 [hep-ph]} \BibitemShut
  {NoStop}%
\bibitem [{\citenamefont {Foster}\ \emph {et~al.}(2022)\citenamefont {Foster},
  \citenamefont {Witte}, \citenamefont {Lawson}, \citenamefont {Linden},
  \citenamefont {Gajjar}, \citenamefont {Weniger},\ and\ \citenamefont
  {Safdi}}]{Foster:2022fxn}%
  \BibitemOpen
  \bibfield  {author} {\bibinfo {author} {\bibfnamefont {J.~W.}\ \bibnamefont
  {Foster}}, \bibinfo {author} {\bibfnamefont {S.~J.}\ \bibnamefont {Witte}},
  \bibinfo {author} {\bibfnamefont {M.}~\bibnamefont {Lawson}}, \bibinfo
  {author} {\bibfnamefont {T.}~\bibnamefont {Linden}}, \bibinfo {author}
  {\bibfnamefont {V.}~\bibnamefont {Gajjar}}, \bibinfo {author} {\bibfnamefont
  {C.}~\bibnamefont {Weniger}},\ and\ \bibinfo {author} {\bibfnamefont {B.~R.}\
  \bibnamefont {Safdi}},\ }\href
  {https://doi.org/10.1103/PhysRevLett.129.251102} {\bibfield  {journal}
  {\bibinfo  {journal} {Phys. Rev. Lett.}\ }\textbf {\bibinfo {volume} {129}},\
  \bibinfo {pages} {251102} (\bibinfo {year} {2022})},\ \Eprint
  {https://arxiv.org/abs/2202.08274} {arXiv:2202.08274 [astro-ph.CO]}
  \BibitemShut {NoStop}%
\bibitem [{\citenamefont {Li}\ \emph {et~al.}(2025)\citenamefont {Li},
  \citenamefont {Chen}, \citenamefont {Guo}, \citenamefont {Chandola},
  \citenamefont {Duan},\ and\ \citenamefont {Houston}}]{Li:2025zgp}%
  \BibitemOpen
  \bibfield  {author} {\bibinfo {author} {\bibfnamefont {M.}~\bibnamefont
  {Li}}, \bibinfo {author} {\bibfnamefont {H.}~\bibnamefont {Chen}}, \bibinfo
  {author} {\bibfnamefont {W.-Q.}\ \bibnamefont {Guo}}, \bibinfo {author}
  {\bibfnamefont {Y.}~\bibnamefont {Chandola}}, \bibinfo {author}
  {\bibfnamefont {B.}~\bibnamefont {Duan}},\ and\ \bibinfo {author}
  {\bibfnamefont {N.}~\bibnamefont {Houston}},\ }\href
  {https://doi.org/10.1088/1674-4527/add863} {\bibfield  {journal} {\bibinfo
  {journal} {Res. Astron. Astrophys.}\ }\textbf {\bibinfo {volume} {25}},\
  \bibinfo {pages} {075010} (\bibinfo {year} {2025})}\BibitemShut {NoStop}%
\bibitem [{\citenamefont {Wang}\ \emph
  {et~al.}(2021{\natexlab{a}})\citenamefont {Wang}, \citenamefont {Bi},
  \citenamefont {Yao},\ and\ \citenamefont {Yin}}]{Wang:2021wae}%
  \BibitemOpen
  \bibfield  {author} {\bibinfo {author} {\bibfnamefont {J.-W.}\ \bibnamefont
  {Wang}}, \bibinfo {author} {\bibfnamefont {X.-J.}\ \bibnamefont {Bi}},
  \bibinfo {author} {\bibfnamefont {R.-M.}\ \bibnamefont {Yao}},\ and\ \bibinfo
  {author} {\bibfnamefont {P.-F.}\ \bibnamefont {Yin}},\ }\href
  {https://doi.org/10.1103/PhysRevD.103.115021} {\bibfield  {journal} {\bibinfo
   {journal} {Phys. Rev. D}\ }\textbf {\bibinfo {volume} {103}},\ \bibinfo
  {pages} {115021} (\bibinfo {year} {2021}{\natexlab{a}})},\ \Eprint
  {https://arxiv.org/abs/2101.02585} {arXiv:2101.02585 [hep-ph]} \BibitemShut
  {NoStop}%
\bibitem [{\citenamefont {Wang}\ \emph
  {et~al.}(2021{\natexlab{b}})\citenamefont {Wang}, \citenamefont {Bi},\ and\
  \citenamefont {Yin}}]{Wang:2021hfb}%
  \BibitemOpen
  \bibfield  {author} {\bibinfo {author} {\bibfnamefont {J.-W.}\ \bibnamefont
  {Wang}}, \bibinfo {author} {\bibfnamefont {X.-J.}\ \bibnamefont {Bi}},\ and\
  \bibinfo {author} {\bibfnamefont {P.-F.}\ \bibnamefont {Yin}},\ }\href
  {https://doi.org/10.1103/PhysRevD.104.103015} {\bibfield  {journal} {\bibinfo
   {journal} {Phys. Rev. D}\ }\textbf {\bibinfo {volume} {104}},\ \bibinfo
  {pages} {103015} (\bibinfo {year} {2021}{\natexlab{b}})},\ \Eprint
  {https://arxiv.org/abs/2109.00877} {arXiv:2109.00877 [astro-ph.HE]}
  \BibitemShut {NoStop}%
\bibitem [{\citenamefont {Dessert}\ \emph {et~al.}(2022)\citenamefont
  {Dessert}, \citenamefont {Dunsky},\ and\ \citenamefont
  {Safdi}}]{Dessert:2022yqq}%
  \BibitemOpen
  \bibfield  {author} {\bibinfo {author} {\bibfnamefont {C.}~\bibnamefont
  {Dessert}}, \bibinfo {author} {\bibfnamefont {D.}~\bibnamefont {Dunsky}},\
  and\ \bibinfo {author} {\bibfnamefont {B.~R.}\ \bibnamefont {Safdi}},\ }\href
  {https://doi.org/10.1103/PhysRevD.105.103034} {\bibfield  {journal} {\bibinfo
   {journal} {Phys. Rev. D}\ }\textbf {\bibinfo {volume} {105}},\ \bibinfo
  {pages} {103034} (\bibinfo {year} {2022})},\ \Eprint
  {https://arxiv.org/abs/2203.04319} {arXiv:2203.04319 [hep-ph]} \BibitemShut
  {NoStop}%
\bibitem [{\citenamefont {Simon}(2019)}]{Simon:2019nxf}%
  \BibitemOpen
  \bibfield  {author} {\bibinfo {author} {\bibfnamefont {J.~D.}\ \bibnamefont
  {Simon}},\ }\href {https://doi.org/10.1146/annurev-astro-091918-104453}
  {\bibfield  {journal} {\bibinfo  {journal} {Annu. Rev. Astron. Astrophys.}\
  }\textbf {\bibinfo {volume} {57}},\ \bibinfo {pages} {375} (\bibinfo {year}
  {2019})},\ \Eprint {https://arxiv.org/abs/1901.05465} {arXiv:1901.05465
  [astro-ph.GA]} \BibitemShut {NoStop}%
\bibitem [{\citenamefont {Bonnivard}\ \emph {et~al.}(2015)\citenamefont
  {Bonnivard} \emph {et~al.}}]{Bonnivard:2015xpq}%
  \BibitemOpen
  \bibfield  {author} {\bibinfo {author} {\bibfnamefont {V.}~\bibnamefont
  {Bonnivard}} \emph {et~al.},\ }\href {https://doi.org/10.1093/mnras/stv1601}
  {\bibfield  {journal} {\bibinfo  {journal} {Mon. Not. R. Astron. Soc.}\
  }\textbf {\bibinfo {volume} {453}},\ \bibinfo {pages} {849} (\bibinfo {year}
  {2015})},\ \Eprint {https://arxiv.org/abs/1504.02048} {arXiv:1504.02048
  [astro-ph.HE]} \BibitemShut {NoStop}%
\bibitem [{\citenamefont {Duerr}\ \emph {et~al.}(2016)\citenamefont {Duerr},
  \citenamefont {Fileviez~P{\'e}rez},\ and\ \citenamefont
  {Smirnov}}]{Duerr_2016}%
  \BibitemOpen
  \bibfield  {author} {\bibinfo {author} {\bibfnamefont {M.}~\bibnamefont
  {Duerr}}, \bibinfo {author} {\bibfnamefont {P.}~\bibnamefont
  {Fileviez~P{\'e}rez}},\ and\ \bibinfo {author} {\bibfnamefont
  {J.}~\bibnamefont {Smirnov}},\ }\href
  {https://doi.org/10.1007/JHEP06(2016)008} {\bibfield  {journal} {\bibinfo
  {journal} {J. High Energy Phys.}\ }\textbf {\bibinfo {volume} {06}}\bibinfo
  {number} { (6)},\ \bibinfo {pages} {008}}\BibitemShut {NoStop}%
\bibitem [{\citenamefont {Abdallah}\ \emph {et~al.}(2020)\citenamefont
  {Abdallah} \emph {et~al.}}]{PhysRevD.102.062001}%
  \BibitemOpen
\bibfield  {number} {  }\bibfield  {author} {\bibinfo {author} {\bibfnamefont
  {H.}~\bibnamefont {Abdallah}} \emph {et~al.} (\bibinfo {collaboration}
  {H.E.S.S. Collaboration}),\ }\href
  {https://doi.org/10.1103/PhysRevD.102.062001} {\bibfield  {journal} {\bibinfo
   {journal} {Phys. Rev. D}\ }\textbf {\bibinfo {volume} {102}},\ \bibinfo
  {pages} {062001} (\bibinfo {year} {2020})}\BibitemShut {NoStop}%
\bibitem [{\citenamefont {Taoso}(2020)}]{Taoso_2020}%
  \BibitemOpen
  \bibfield  {author} {\bibinfo {author} {\bibfnamefont {M.}~\bibnamefont
  {Taoso}},\ }\href {https://doi.org/10.1088/1742-6596/1468/1/012019}
  {\bibfield  {journal} {\bibinfo  {journal} {J. Phys. Conf. Ser.}\ }\textbf
  {\bibinfo {volume} {1468}},\ \bibinfo {pages} {012019} (\bibinfo {year}
  {2020})}\BibitemShut {NoStop}%
\bibitem [{\citenamefont {Ayad}\ and\ \citenamefont {Beck}(2022)}]{Ayad_2022}%
  \BibitemOpen
  \bibfield  {author} {\bibinfo {author} {\bibfnamefont {A.}~\bibnamefont
  {Ayad}}\ and\ \bibinfo {author} {\bibfnamefont {G.}~\bibnamefont {Beck}},\
  }\href {https://doi.org/10.1088/1475-7516/2022/03/005} {\bibfield  {journal}
  {\bibinfo  {journal} {J. Cosmol. Astropart. Phys.}\ }\textbf {\bibinfo
  {volume} {2022}}\bibinfo  {number} { (03)},\ \bibinfo {pages}
  {005}}\BibitemShut {NoStop}%
\bibitem [{\citenamefont {Darling}(2020{\natexlab{a}})}]{Darling2020PRL}%
  \BibitemOpen
\bibfield  {number} {  }\bibfield  {author} {\bibinfo {author} {\bibfnamefont
  {J.}~\bibnamefont {Darling}},\ }\href
  {https://doi.org/10.1103/PhysRevLett.125.121103} {\bibfield  {journal}
  {\bibinfo  {journal} {Phys. Rev. Lett.}\ }\textbf {\bibinfo {volume} {125}},\
  \bibinfo {pages} {121103} (\bibinfo {year} {2020}{\natexlab{a}})},\ \Eprint
  {https://arxiv.org/abs/2008.01877} {arXiv:2008.01877 [astro-ph.CO]}
  \BibitemShut {NoStop}%
\bibitem [{\citenamefont {Darling}(2020{\natexlab{b}})}]{Darling2020ApJL}%
  \BibitemOpen
  \bibfield  {author} {\bibinfo {author} {\bibfnamefont {J.}~\bibnamefont
  {Darling}},\ }\href {https://doi.org/10.3847/2041-8213/abb23f} {\bibfield
  {journal} {\bibinfo  {journal} {Astrophys. J. Lett.}\ }\textbf {\bibinfo
  {volume} {900}},\ \bibinfo {pages} {L28} (\bibinfo {year}
  {2020}{\natexlab{b}})},\ \Eprint {https://arxiv.org/abs/2008.11188}
  {arXiv:2008.11188 [astro-ph.CO]} \BibitemShut {NoStop}%
\bibitem [{\citenamefont {Battye}\ \emph {et~al.}(2022)\citenamefont {Battye},
  \citenamefont {Darling}, \citenamefont {McDonald},\ and\ \citenamefont
  {Srinivasan}}]{Battye2022VLA}%
  \BibitemOpen
  \bibfield  {author} {\bibinfo {author} {\bibfnamefont {R.~A.}\ \bibnamefont
  {Battye}}, \bibinfo {author} {\bibfnamefont {J.}~\bibnamefont {Darling}},
  \bibinfo {author} {\bibfnamefont {J.~I.}\ \bibnamefont {McDonald}},\ and\
  \bibinfo {author} {\bibfnamefont {S.}~\bibnamefont {Srinivasan}},\ }\href
  {https://doi.org/10.1103/PhysRevD.105.L021305} {\bibfield  {journal}
  {\bibinfo  {journal} {Phys. Rev. D}\ }\textbf {\bibinfo {volume} {105}},\
  \bibinfo {pages} {L021305} (\bibinfo {year} {2022})},\ \Eprint
  {https://arxiv.org/abs/2107.01225} {arXiv:2107.01225 [astro-ph.HE]}
  \BibitemShut {NoStop}%
\bibitem [{\citenamefont {Foster}\ \emph {et~al.}(2020)\citenamefont {Foster},
  \citenamefont {Kahn}, \citenamefont {Macias}, \citenamefont {Sun},
  \citenamefont {Eatough}, \citenamefont {Kondratiev}, \citenamefont {Peters},
  \citenamefont {Weniger},\ and\ \citenamefont {Safdi}}]{Foster:2020pgt}%
  \BibitemOpen
  \bibfield  {author} {\bibinfo {author} {\bibfnamefont {J.~W.}\ \bibnamefont
  {Foster}}, \bibinfo {author} {\bibfnamefont {Y.}~\bibnamefont {Kahn}},
  \bibinfo {author} {\bibfnamefont {O.}~\bibnamefont {Macias}}, \bibinfo
  {author} {\bibfnamefont {Z.}~\bibnamefont {Sun}}, \bibinfo {author}
  {\bibfnamefont {R.~P.}\ \bibnamefont {Eatough}}, \bibinfo {author}
  {\bibfnamefont {V.~I.}\ \bibnamefont {Kondratiev}}, \bibinfo {author}
  {\bibfnamefont {W.~M.}\ \bibnamefont {Peters}}, \bibinfo {author}
  {\bibfnamefont {C.}~\bibnamefont {Weniger}},\ and\ \bibinfo {author}
  {\bibfnamefont {B.~R.}\ \bibnamefont {Safdi}},\ }\href
  {https://doi.org/10.1103/PhysRevLett.125.171301} {\bibfield  {journal}
  {\bibinfo  {journal} {Phys. Rev. Lett.}\ }\textbf {\bibinfo {volume} {125}},\
  \bibinfo {pages} {171301} (\bibinfo {year} {2020})},\ \Eprint
  {https://arxiv.org/abs/2004.00011} {arXiv:2004.00011 [astro-ph.CO]}
  \BibitemShut {NoStop}%
\bibitem [{\citenamefont {{Fontaine}}\ \emph {et~al.}(2001)\citenamefont
  {{Fontaine}}, \citenamefont {{Brassard}},\ and\ \citenamefont
  {{Bergeron}}}]{Fontaine2001}%
  \BibitemOpen
  \bibfield  {author} {\bibinfo {author} {\bibfnamefont {G.}~\bibnamefont
  {{Fontaine}}}, \bibinfo {author} {\bibfnamefont {P.}~\bibnamefont
  {{Brassard}}},\ and\ \bibinfo {author} {\bibfnamefont {P.}~\bibnamefont
  {{Bergeron}}},\ }\href {https://doi.org/10.1086/319535} {\bibfield  {journal}
  {\bibinfo  {journal} {Publ. Astron. Soc. Pac.}\ }\textbf {\bibinfo {volume}
  {113}},\ \bibinfo {pages} {409} (\bibinfo {year} {2001})}\BibitemShut
  {NoStop}%
\bibitem [{\citenamefont {Heger}\ \emph {et~al.}(2003)\citenamefont {Heger},
  \citenamefont {Fryer}, \citenamefont {Woosley}, \citenamefont {Langer},\ and\
  \citenamefont {Hartmann}}]{Heger:2002by}%
  \BibitemOpen
  \bibfield  {author} {\bibinfo {author} {\bibfnamefont {A.}~\bibnamefont
  {Heger}}, \bibinfo {author} {\bibfnamefont {C.~L.}\ \bibnamefont {Fryer}},
  \bibinfo {author} {\bibfnamefont {S.~E.}\ \bibnamefont {Woosley}}, \bibinfo
  {author} {\bibfnamefont {N.}~\bibnamefont {Langer}},\ and\ \bibinfo {author}
  {\bibfnamefont {D.~H.}\ \bibnamefont {Hartmann}},\ }\href
  {https://doi.org/10.1086/375341} {\bibfield  {journal} {\bibinfo  {journal}
  {Astrophys. J.}\ }\textbf {\bibinfo {volume} {591}},\ \bibinfo {pages} {288}
  (\bibinfo {year} {2003})},\ \Eprint {https://arxiv.org/abs/astro-ph/0212469}
  {arXiv:astro-ph/0212469} \BibitemShut {NoStop}%
\bibitem [{\citenamefont {{Ferrario}}\ \emph {et~al.}(2020)\citenamefont
  {{Ferrario}}, \citenamefont {{Wickramasinghe}},\ and\ \citenamefont
  {{Kawka}}}]{Ferrario2020}%
  \BibitemOpen
  \bibfield  {author} {\bibinfo {author} {\bibfnamefont {L.}~\bibnamefont
  {{Ferrario}}}, \bibinfo {author} {\bibfnamefont {D.}~\bibnamefont
  {{Wickramasinghe}}},\ and\ \bibinfo {author} {\bibfnamefont {A.}~\bibnamefont
  {{Kawka}}},\ }\href {https://doi.org/10.1016/j.asr.2019.11.012} {\bibfield
  {journal} {\bibinfo  {journal} {Adv. Space Res.}\ }\textbf {\bibinfo {volume}
  {66}},\ \bibinfo {pages} {1025} (\bibinfo {year} {2020})},\ \Eprint
  {https://arxiv.org/abs/2001.10147} {arXiv:2001.10147 [astro-ph.SR]}
  \BibitemShut {NoStop}%
\bibitem [{\citenamefont {{Bagnulo}}\ and\ \citenamefont
  {{Landstreet}}(2021)}]{Bagnulo2021}%
  \BibitemOpen
  \bibfield  {author} {\bibinfo {author} {\bibfnamefont {S.}~\bibnamefont
  {{Bagnulo}}}\ and\ \bibinfo {author} {\bibfnamefont {J.~D.}\ \bibnamefont
  {{Landstreet}}},\ }\href {https://doi.org/10.1093/mnras/stab2046} {\bibfield
  {journal} {\bibinfo  {journal} {Mon. Not. R. Astron. Soc.}\ }\textbf
  {\bibinfo {volume} {507}},\ \bibinfo {pages} {5902} (\bibinfo {year}
  {2021})},\ \Eprint {https://arxiv.org/abs/2106.11109} {arXiv:2106.11109
  [astro-ph.SR]} \BibitemShut {NoStop}%
\bibitem [{\citenamefont {{Bagnulo}}\ and\ \citenamefont
  {{Landstreet}}(2024)}]{Bagnulo2024}%
  \BibitemOpen
  \bibfield  {author} {\bibinfo {author} {\bibfnamefont {S.}~\bibnamefont
  {{Bagnulo}}}\ and\ \bibinfo {author} {\bibfnamefont {J.~D.}\ \bibnamefont
  {{Landstreet}}},\ }\href {https://doi.org/10.1051/0004-6361/202451386}
  {\bibfield  {journal} {\bibinfo  {journal} {Astron. Astrophys.}\ }\textbf
  {\bibinfo {volume} {692}},\ \bibinfo {pages} {A174} (\bibinfo {year}
  {2024})},\ \Eprint {https://arxiv.org/abs/2411.10270} {arXiv:2411.10270
  [astro-ph.SR]} \BibitemShut {NoStop}%
\bibitem [{\citenamefont {Mohapatra}\ and\ \citenamefont
  {Blackman}(2024)}]{Mohapatra:2024sdz}%
  \BibitemOpen
  \bibfield  {author} {\bibinfo {author} {\bibfnamefont {A.}~\bibnamefont
  {Mohapatra}}\ and\ \bibinfo {author} {\bibfnamefont {E.~G.}\ \bibnamefont
  {Blackman}},\ }\href@noop {} {\bibinfo {title} {{Constraining the origin of
  magnetic white dwarfs}}} (\bibinfo {year} {2024}),\ \Eprint
  {https://arxiv.org/abs/2412.05400} {arXiv:2412.05400 [astro-ph.SR]}
  \BibitemShut {NoStop}%
\bibitem [{\citenamefont {{Dessert}}\ \emph {et~al.}(2019)\citenamefont
  {{Dessert}}, \citenamefont {{Long}},\ and\ \citenamefont
  {{Safdi}}}]{Dessert2019}%
  \BibitemOpen
  \bibfield  {author} {\bibinfo {author} {\bibfnamefont {C.}~\bibnamefont
  {{Dessert}}}, \bibinfo {author} {\bibfnamefont {A.~J.}\ \bibnamefont
  {{Long}}},\ and\ \bibinfo {author} {\bibfnamefont {B.~R.}\ \bibnamefont
  {{Safdi}}},\ }\href {https://doi.org/10.1103/PhysRevLett.123.061104}
  {\bibfield  {journal} {\bibinfo  {journal} {Phys. Rev. Lett.}\ }\textbf
  {\bibinfo {volume} {123}},\ \bibinfo {eid} {061104} (\bibinfo {year}
  {2019})},\ \Eprint {https://arxiv.org/abs/1903.05088} {arXiv:1903.05088
  [hep-ph]} \BibitemShut {NoStop}%
\bibitem [{\citenamefont {{Hardy}}\ and\ \citenamefont
  {{Song}}(2023)}]{Hardy2023}%
  \BibitemOpen
  \bibfield  {author} {\bibinfo {author} {\bibfnamefont {E.}~\bibnamefont
  {{Hardy}}}\ and\ \bibinfo {author} {\bibfnamefont {N.}~\bibnamefont
  {{Song}}},\ }\href {https://doi.org/10.1103/PhysRevD.107.115035} {\bibfield
  {journal} {\bibinfo  {journal} {Phys. Rev. D}\ }\textbf {\bibinfo {volume}
  {107}},\ \bibinfo {eid} {115035} (\bibinfo {year} {2023})},\ \Eprint
  {https://arxiv.org/abs/2212.09756} {arXiv:2212.09756 [hep-ph]} \BibitemShut
  {NoStop}%
\bibitem [{\citenamefont {Leroy}\ \emph {et~al.}(2020)\citenamefont {Leroy},
  \citenamefont {Chianese}, \citenamefont {Edwards},\ and\ \citenamefont
  {Weniger}}]{Leroy:2019ghm}%
  \BibitemOpen
  \bibfield  {author} {\bibinfo {author} {\bibfnamefont {M.}~\bibnamefont
  {Leroy}}, \bibinfo {author} {\bibfnamefont {M.}~\bibnamefont {Chianese}},
  \bibinfo {author} {\bibfnamefont {T.~D.~P.}\ \bibnamefont {Edwards}},\ and\
  \bibinfo {author} {\bibfnamefont {C.}~\bibnamefont {Weniger}},\ }\href
  {https://doi.org/10.1103/PhysRevD.101.123003} {\bibfield  {journal} {\bibinfo
   {journal} {Phys. Rev. D}\ }\textbf {\bibinfo {volume} {101}},\ \bibinfo
  {pages} {123003} (\bibinfo {year} {2020})},\ \Eprint
  {https://arxiv.org/abs/1912.08815} {arXiv:1912.08815 [hep-ph]} \BibitemShut
  {NoStop}%
\bibitem [{\citenamefont {{McDonald}}\ \emph {et~al.}(2023)\citenamefont
  {{McDonald}}, \citenamefont {{Garbrecht}},\ and\ \citenamefont
  {{Millington}}}]{McDonald2023}%
  \BibitemOpen
  \bibfield  {author} {\bibinfo {author} {\bibfnamefont {J.~I.}\ \bibnamefont
  {{McDonald}}}, \bibinfo {author} {\bibfnamefont {B.}~\bibnamefont
  {{Garbrecht}}},\ and\ \bibinfo {author} {\bibfnamefont {P.}~\bibnamefont
  {{Millington}}},\ }\href {https://doi.org/10.1088/1475-7516/2023/12/031}
  {\bibfield  {journal} {\bibinfo  {journal} {J. Cosmol. Astropart. Phys.}\
  }\textbf {\bibinfo {volume} {2023}}\bibfield  {number} {\bibinfo  {number} {
  (12)},\ \bibinfo {eid} {031}},\ }\Eprint {https://arxiv.org/abs/2307.11812}
  {arXiv:2307.11812 [hep-ph]} \BibitemShut {NoStop}%
\bibitem [{\citenamefont {McDonald}\ and\ \citenamefont
  {Witte}(2023)}]{McDonald:2023shx}%
  \BibitemOpen
  \bibfield  {author} {\bibinfo {author} {\bibfnamefont {J.~I.}\ \bibnamefont
  {McDonald}}\ and\ \bibinfo {author} {\bibfnamefont {S.~J.}\ \bibnamefont
  {Witte}},\ }\href {https://doi.org/10.1103/PhysRevD.108.103021} {\bibfield
  {journal} {\bibinfo  {journal} {Phys. Rev. D}\ }\textbf {\bibinfo {volume}
  {108}},\ \bibinfo {pages} {103021} (\bibinfo {year} {2023})},\ \Eprint
  {https://arxiv.org/abs/2309.08655} {arXiv:2309.08655 [hep-ph]} \BibitemShut
  {NoStop}%
\bibitem [{\citenamefont {Nauenberg}(1972)}]{Nauenberg1972}%
  \BibitemOpen
  \bibfield  {author} {\bibinfo {author} {\bibfnamefont {M.}~\bibnamefont
  {Nauenberg}},\ }\href {https://doi.org/10.1086/151568} {\bibfield  {journal}
  {\bibinfo  {journal} {Astrophys. J.}\ }\textbf {\bibinfo {volume} {175}},\
  \bibinfo {pages} {417} (\bibinfo {year} {1972})}\BibitemShut {NoStop}%
\bibitem [{\citenamefont {{Parsons}}\ \emph {et~al.}(2017)\citenamefont
  {{Parsons}}, \citenamefont {{G{\"a}nsicke}}, \citenamefont {{Marsh}},
  \citenamefont {{Ashley}}, \citenamefont {{Bours}}, \citenamefont {{Breedt}},
  \citenamefont {{Burleigh}}, \citenamefont {{Copperwheat}}, \citenamefont
  {{Dhillon}}, \citenamefont {{Green}}, \citenamefont {{Hardy}}, \citenamefont
  {{Hermes}}, \citenamefont {{Irawati}}, \citenamefont {{Kerry}}, \citenamefont
  {{Littlefair}}, \citenamefont {{McAllister}}, \citenamefont {{Rattanasoon}},
  \citenamefont {{Rebassa-Mansergas}}, \citenamefont {{Sahman}},\ and\
  \citenamefont {{Schreiber}}}]{Parsons2017}%
  \BibitemOpen
  \bibfield  {author} {\bibinfo {author} {\bibfnamefont {S.~G.}\ \bibnamefont
  {{Parsons}}}, \bibinfo {author} {\bibfnamefont {B.~T.}\ \bibnamefont
  {{G{\"a}nsicke}}}, \bibinfo {author} {\bibfnamefont {T.~R.}\ \bibnamefont
  {{Marsh}}}, \bibinfo {author} {\bibfnamefont {R.~P.}\ \bibnamefont
  {{Ashley}}}, \bibinfo {author} {\bibfnamefont {M.~C.~P.}\ \bibnamefont
  {{Bours}}}, \bibinfo {author} {\bibfnamefont {E.}~\bibnamefont {{Breedt}}},
  \bibinfo {author} {\bibfnamefont {M.~R.}\ \bibnamefont {{Burleigh}}},
  \bibinfo {author} {\bibfnamefont {C.~M.}\ \bibnamefont {{Copperwheat}}},
  \bibinfo {author} {\bibfnamefont {V.~S.}\ \bibnamefont {{Dhillon}}}, \bibinfo
  {author} {\bibfnamefont {M.}~\bibnamefont {{Green}}}, \bibinfo {author}
  {\bibfnamefont {L.~K.}\ \bibnamefont {{Hardy}}}, \bibinfo {author}
  {\bibfnamefont {J.~J.}\ \bibnamefont {{Hermes}}}, \bibinfo {author}
  {\bibfnamefont {P.}~\bibnamefont {{Irawati}}}, \bibinfo {author}
  {\bibfnamefont {P.}~\bibnamefont {{Kerry}}}, \bibinfo {author} {\bibfnamefont
  {S.~P.}\ \bibnamefont {{Littlefair}}}, \bibinfo {author} {\bibfnamefont
  {M.~J.}\ \bibnamefont {{McAllister}}}, \bibinfo {author} {\bibfnamefont
  {S.}~\bibnamefont {{Rattanasoon}}}, \bibinfo {author} {\bibfnamefont
  {A.}~\bibnamefont {{Rebassa-Mansergas}}}, \bibinfo {author} {\bibfnamefont
  {D.~I.}\ \bibnamefont {{Sahman}}},\ and\ \bibinfo {author} {\bibfnamefont
  {M.~R.}\ \bibnamefont {{Schreiber}}},\ }\href
  {https://doi.org/10.1093/mnras/stx1522} {\bibfield  {journal} {\bibinfo
  {journal} {Mon. Not. R. Astron. Soc.}\ }\textbf {\bibinfo {volume} {470}},\
  \bibinfo {pages} {4473} (\bibinfo {year} {2017})},\ \Eprint
  {https://arxiv.org/abs/1706.05016} {arXiv:1706.05016 [astro-ph.SR]}
  \BibitemShut {NoStop}%
\bibitem [{\citenamefont {{Madej}}\ \emph {et~al.}(2004)\citenamefont
  {{Madej}}, \citenamefont {{Nale{\.z}yty}},\ and\ \citenamefont
  {{Althaus}}}]{Madej2004}%
  \BibitemOpen
  \bibfield  {author} {\bibinfo {author} {\bibfnamefont {J.}~\bibnamefont
  {{Madej}}}, \bibinfo {author} {\bibfnamefont {M.}~\bibnamefont
  {{Nale{\.z}yty}}},\ and\ \bibinfo {author} {\bibfnamefont {L.~G.}\
  \bibnamefont {{Althaus}}},\ }\href
  {https://doi.org/10.1051/0004-6361:20040120} {\bibfield  {journal} {\bibinfo
  {journal} {Astron. Astrophys.}\ }\textbf {\bibinfo {volume} {419}},\ \bibinfo
  {pages} {L5} (\bibinfo {year} {2004})},\ \Eprint
  {https://arxiv.org/abs/astro-ph/0404344} {arXiv:astro-ph/0404344 [astro-ph]}
  \BibitemShut {NoStop}%
\bibitem [{\citenamefont {{Kepler}}\ \emph {et~al.}(2007)\citenamefont
  {{Kepler}}, \citenamefont {{Kleinman}}, \citenamefont {{Nitta}},
  \citenamefont {{Koester}}, \citenamefont {{Castanheira}}, \citenamefont
  {{Giovannini}}, \citenamefont {{Costa}},\ and\ \citenamefont
  {{Althaus}}}]{Kepler2007}%
  \BibitemOpen
  \bibfield  {author} {\bibinfo {author} {\bibfnamefont {S.~O.}\ \bibnamefont
  {{Kepler}}}, \bibinfo {author} {\bibfnamefont {S.~J.}\ \bibnamefont
  {{Kleinman}}}, \bibinfo {author} {\bibfnamefont {A.}~\bibnamefont {{Nitta}}},
  \bibinfo {author} {\bibfnamefont {D.}~\bibnamefont {{Koester}}}, \bibinfo
  {author} {\bibfnamefont {B.~G.}\ \bibnamefont {{Castanheira}}}, \bibinfo
  {author} {\bibfnamefont {O.}~\bibnamefont {{Giovannini}}}, \bibinfo {author}
  {\bibfnamefont {A.~F.~M.}\ \bibnamefont {{Costa}}},\ and\ \bibinfo {author}
  {\bibfnamefont {L.}~\bibnamefont {{Althaus}}},\ }\href
  {https://doi.org/10.1111/j.1365-2966.2006.11388.x} {\bibfield  {journal}
  {\bibinfo  {journal} {Mon. Not. R. Astron. Soc.}\ }\textbf {\bibinfo {volume}
  {375}},\ \bibinfo {pages} {1315} (\bibinfo {year} {2007})},\ \Eprint
  {https://arxiv.org/abs/astro-ph/0612277} {arXiv:astro-ph/0612277 [astro-ph]}
  \BibitemShut {NoStop}%
\bibitem [{\citenamefont {{Alexander}}\ \emph {et~al.}(2023)\citenamefont
  {{Alexander}}, \citenamefont {{Vincenzo}}, \citenamefont {{Ji}},
  \citenamefont {{Richstein}}, \citenamefont {{Jordan}},\ and\ \citenamefont
  {{Gibson}}}]{Alexander2023}%
  \BibitemOpen
  \bibfield  {author} {\bibinfo {author} {\bibfnamefont {R.~K.}\ \bibnamefont
  {{Alexander}}}, \bibinfo {author} {\bibfnamefont {F.}~\bibnamefont
  {{Vincenzo}}}, \bibinfo {author} {\bibfnamefont {A.~P.}\ \bibnamefont
  {{Ji}}}, \bibinfo {author} {\bibfnamefont {H.}~\bibnamefont {{Richstein}}},
  \bibinfo {author} {\bibfnamefont {C.~J.}\ \bibnamefont {{Jordan}}},\ and\
  \bibinfo {author} {\bibfnamefont {B.~K.}\ \bibnamefont {{Gibson}}},\ }\href
  {https://doi.org/10.1093/mnras/stad1312} {\bibfield  {journal} {\bibinfo
  {journal} {Mon. Not. R. Astron. Soc.}\ }\textbf {\bibinfo {volume} {522}},\
  \bibinfo {pages} {5415} (\bibinfo {year} {2023})},\ \Eprint
  {https://arxiv.org/abs/2303.12530} {arXiv:2303.12530 [astro-ph.GA]}
  \BibitemShut {NoStop}%
\bibitem [{\citenamefont {{Sacchi}}\ \emph {et~al.}(2021)\citenamefont
  {{Sacchi}} \emph {et~al.}}]{Sacchi2021}%
  \BibitemOpen
  \bibfield  {author} {\bibinfo {author} {\bibfnamefont {E.}~\bibnamefont
  {{Sacchi}}} \emph {et~al.},\ }\href
  {https://doi.org/10.3847/2041-8213/ac2aa3} {\bibfield  {journal} {\bibinfo
  {journal} {Astrophys. J. Lett.}\ }\textbf {\bibinfo {volume} {920}},\
  \bibinfo {eid} {L19} (\bibinfo {year} {2021})},\ \Eprint
  {https://arxiv.org/abs/2108.04271} {arXiv:2108.04271 [astro-ph.GA]}
  \BibitemShut {NoStop}%
\bibitem [{\citenamefont {{Ji}}\ \emph {et~al.}(2023)\citenamefont {{Ji}},
  \citenamefont {{Simon}}, \citenamefont {{Roederer}}, \citenamefont {{Magg}},
  \citenamefont {{Frebel}}, \citenamefont {{Johnson}}, \citenamefont
  {{Klessen}}, \citenamefont {{Magg}}, \citenamefont {{Cescutti}},
  \citenamefont {{Mateo}}, \citenamefont {{Bergemann}},\ and\ \citenamefont
  {{Bailey}}}]{Ji2023}%
  \BibitemOpen
  \bibfield  {author} {\bibinfo {author} {\bibfnamefont {A.~P.}\ \bibnamefont
  {{Ji}}}, \bibinfo {author} {\bibfnamefont {J.~D.}\ \bibnamefont {{Simon}}},
  \bibinfo {author} {\bibfnamefont {I.~U.}\ \bibnamefont {{Roederer}}},
  \bibinfo {author} {\bibfnamefont {E.}~\bibnamefont {{Magg}}}, \bibinfo
  {author} {\bibfnamefont {A.}~\bibnamefont {{Frebel}}}, \bibinfo {author}
  {\bibfnamefont {C.~I.}\ \bibnamefont {{Johnson}}}, \bibinfo {author}
  {\bibfnamefont {R.~S.}\ \bibnamefont {{Klessen}}}, \bibinfo {author}
  {\bibfnamefont {M.}~\bibnamefont {{Magg}}}, \bibinfo {author} {\bibfnamefont
  {G.}~\bibnamefont {{Cescutti}}}, \bibinfo {author} {\bibfnamefont
  {M.}~\bibnamefont {{Mateo}}}, \bibinfo {author} {\bibfnamefont
  {M.}~\bibnamefont {{Bergemann}}},\ and\ \bibinfo {author} {\bibfnamefont
  {J.~I.}\ \bibnamefont {{Bailey}}},\ }\href
  {https://doi.org/10.3847/1538-3881/acad84} {\bibfield  {journal} {\bibinfo
  {journal} {Astron. J.}\ }\textbf {\bibinfo {volume} {165}},\ \bibinfo {eid}
  {100} (\bibinfo {year} {2023})},\ \Eprint {https://arxiv.org/abs/2207.03499}
  {arXiv:2207.03499 [astro-ph.GA]} \BibitemShut {NoStop}%
\bibitem [{\citenamefont {{Kroupa}}(2002)}]{Kroupa2002}%
  \BibitemOpen
  \bibfield  {author} {\bibinfo {author} {\bibfnamefont {P.}~\bibnamefont
  {{Kroupa}}},\ }\href {https://doi.org/10.1126/science.1067524} {\bibfield
  {journal} {\bibinfo  {journal} {Science}\ }\textbf {\bibinfo {volume}
  {295}},\ \bibinfo {pages} {82} (\bibinfo {year} {2002})},\ \Eprint
  {https://arxiv.org/abs/astro-ph/0201098} {arXiv:astro-ph/0201098 [astro-ph]}
  \BibitemShut {NoStop}%
\bibitem [{\citenamefont {{Chabrier}}\ and\ \citenamefont
  {{Baraffe}}(2000)}]{2000ARA&A..38..337C}%
  \BibitemOpen
  \bibfield  {author} {\bibinfo {author} {\bibfnamefont {G.}~\bibnamefont
  {{Chabrier}}}\ and\ \bibinfo {author} {\bibfnamefont {I.}~\bibnamefont
  {{Baraffe}}},\ }\href {https://doi.org/10.1146/annurev.astro.38.1.337}
  {\bibfield  {journal} {\bibinfo  {journal} {Annu. Rev. Astron. Astrophys.}\
  }\textbf {\bibinfo {volume} {38}},\ \bibinfo {pages} {337} (\bibinfo {year}
  {2000})},\ \Eprint {https://arxiv.org/abs/astro-ph/0006383}
  {arXiv:astro-ph/0006383 [astro-ph]} \BibitemShut {NoStop}%
\bibitem [{\citenamefont {Holberg}(2009)}]{Holberg2009}%
  \BibitemOpen
  \bibfield  {author} {\bibinfo {author} {\bibfnamefont {J.~B.}\ \bibnamefont
  {Holberg}},\ }\href {https://doi.org/10.1088/1742-6596/172/1/012022}
  {\bibfield  {journal} {\bibinfo  {journal} {J. Phys. Conf. Ser.}\ }\textbf
  {\bibinfo {volume} {172}},\ \bibinfo {pages} {012022} (\bibinfo {year}
  {2009})}\BibitemShut {NoStop}%
\bibitem [{\citenamefont {{Toonen}}\ \emph {et~al.}(2017)\citenamefont
  {{Toonen}}, \citenamefont {{Hollands}}, \citenamefont {{G{\"a}nsicke}},\ and\
  \citenamefont {{Boekholt}}}]{Toonen2017}%
  \BibitemOpen
  \bibfield  {author} {\bibinfo {author} {\bibfnamefont {S.}~\bibnamefont
  {{Toonen}}}, \bibinfo {author} {\bibfnamefont {M.}~\bibnamefont
  {{Hollands}}}, \bibinfo {author} {\bibfnamefont {B.~T.}\ \bibnamefont
  {{G{\"a}nsicke}}},\ and\ \bibinfo {author} {\bibfnamefont {T.}~\bibnamefont
  {{Boekholt}}},\ }\href {https://doi.org/10.1051/0004-6361/201629978}
  {\bibfield  {journal} {\bibinfo  {journal} {Astron. Astrophys.}\ }\textbf
  {\bibinfo {volume} {602}},\ \bibinfo {eid} {A16} (\bibinfo {year} {2017})},\
  \Eprint {https://arxiv.org/abs/1703.06893} {arXiv:1703.06893 [astro-ph.SR]}
  \BibitemShut {NoStop}%
\bibitem [{\citenamefont {{Burkert}}(1995)}]{Burkert1995}%
  \BibitemOpen
  \bibfield  {author} {\bibinfo {author} {\bibfnamefont {A.}~\bibnamefont
  {{Burkert}}},\ }\href {https://doi.org/10.1086/309560} {\bibfield  {journal}
  {\bibinfo  {journal} {Astrophys. J. Lett.}\ }\textbf {\bibinfo {volume}
  {447}},\ \bibinfo {pages} {L25} (\bibinfo {year} {1995})},\ \Eprint
  {https://arxiv.org/abs/astro-ph/9504041} {arXiv:astro-ph/9504041 [astro-ph]}
  \BibitemShut {NoStop}%
\bibitem [{\citenamefont {{Zhao}}(1996)}]{Zhao1996}%
  \BibitemOpen
  \bibfield  {author} {\bibinfo {author} {\bibfnamefont {H.}~\bibnamefont
  {{Zhao}}},\ }\href {https://doi.org/10.1093/mnras/278.2.488} {\bibfield
  {journal} {\bibinfo  {journal} {Mon. Not. R. Astron. Soc.}\ }\textbf
  {\bibinfo {volume} {278}},\ \bibinfo {pages} {488} (\bibinfo {year}
  {1996})},\ \Eprint {https://arxiv.org/abs/astro-ph/9509122}
  {arXiv:astro-ph/9509122 [astro-ph]} \BibitemShut {NoStop}%
\bibitem [{\citenamefont {{Binney}}\ and\ \citenamefont
  {{Tremaine}}(1987)}]{GalacticDynamics}%
  \BibitemOpen
  \bibfield  {author} {\bibinfo {author} {\bibfnamefont {J.}~\bibnamefont
  {{Binney}}}\ and\ \bibinfo {author} {\bibfnamefont {S.}~\bibnamefont
  {{Tremaine}}},\ }\href@noop {} {\emph {\bibinfo {title} {{Galactic
  dynamics}}}}\ (\bibinfo  {publisher} {Princeton University Press},\ \bibinfo
  {address} {Princeton, NJ},\ \bibinfo {year} {1987})\BibitemShut {NoStop}%
\bibitem [{\citenamefont {Simon}\ \emph {et~al.}(2015)\citenamefont {Simon}
  \emph {et~al.}}]{Simon2015tfc}%
  \BibitemOpen
  \bibfield  {author} {\bibinfo {author} {\bibfnamefont {J.~D.}\ \bibnamefont
  {Simon}} \emph {et~al.} (\bibinfo {collaboration} {DES}),\ }\href
  {https://doi.org/10.1088/0004-637X/808/1/95} {\bibfield  {journal} {\bibinfo
  {journal} {Astrophys. J.}\ }\textbf {\bibinfo {volume} {808}},\ \bibinfo
  {pages} {95} (\bibinfo {year} {2015})},\ \Eprint
  {https://arxiv.org/abs/1504.02889} {arXiv:1504.02889 [astro-ph.GA]}
  \BibitemShut {NoStop}%
\bibitem [{\citenamefont {{Jonas}}\ and\ \citenamefont {{MeerKAT
  Team}}(2016)}]{Jonas2016}%
  \BibitemOpen
  \bibfield  {author} {\bibinfo {author} {\bibfnamefont {J.}~\bibnamefont
  {{Jonas}}}\ and\ \bibinfo {author} {\bibnamefont {{MeerKAT Team}}},\ }in\
  \href {https://doi.org/10.22323/1.277.0001} {\emph {\bibinfo {booktitle}
  {MeerKAT Science: On the Pathway to the SKA}}},\ \bibinfo {series}
  {Proceedings of Science}, Vol.\ \bibinfo {volume} {277}\ (\bibinfo
  {publisher} {SISSA},\ \bibinfo {address} {Trieste},\ \bibinfo {year} {2016})\
  p.\ \bibinfo {pages} {001}\BibitemShut {NoStop}%
\bibitem [{\citenamefont {Badenhorst}\ \emph {et~al.}(2026)\citenamefont
  {Badenhorst}, \citenamefont {Sarkis}, \citenamefont {Ma}, \citenamefont
  {Guo}, \citenamefont {Beck}, \citenamefont {Yuan}, \citenamefont
  {J{\'o}zsa},\ and\ \citenamefont
  {Murray}}]{badenhorst2026dwarfgalaxyreticulumiis}%
  \BibitemOpen
  \bibfield  {author} {\bibinfo {author} {\bibfnamefont {P.}~\bibnamefont
  {Badenhorst}}, \bibinfo {author} {\bibfnamefont {M.}~\bibnamefont {Sarkis}},
  \bibinfo {author} {\bibfnamefont {Y.-Z.}\ \bibnamefont {Ma}}, \bibinfo
  {author} {\bibfnamefont {W.-Q.}\ \bibnamefont {Guo}}, \bibinfo {author}
  {\bibfnamefont {G.}~\bibnamefont {Beck}}, \bibinfo {author} {\bibfnamefont
  {Q.}~\bibnamefont {Yuan}}, \bibinfo {author} {\bibfnamefont {G.~I.~G.}\
  \bibnamefont {J{\'o}zsa}},\ and\ \bibinfo {author} {\bibfnamefont {S.~G.}\
  \bibnamefont {Murray}},\ }\href@noop {} {\bibinfo {title} {{Dwarf Galaxy
  Reticulum II's MeerKAT L-Band Observation: Constraining WIMP Dark Matter}}}
  (\bibinfo {year} {2026}),\ \Eprint {https://arxiv.org/abs/2610.39752}
  {arXiv:2610.39752 [astro-ph.CO]} \BibitemShut {NoStop}%
\bibitem [{\citenamefont {{J{\'o}zsa}}\ \emph {et~al.}(2020)\citenamefont
  {{J{\'o}zsa}}, \citenamefont {{White}}, \citenamefont {{Thorat}},
  \citenamefont {{Smirnov}}, \citenamefont {{Serra}}, \citenamefont
  {{Ramatsoku}}, \citenamefont {{Ramaila}}, \citenamefont {{Perkins}},
  \citenamefont {{Moln{\'a}r}}, \citenamefont {{Makhathini}}, \citenamefont
  {{Maccagni}}, \citenamefont {{Kleiner}}, \citenamefont {{Kamphuis}},
  \citenamefont {{Hugo}}, \citenamefont {{de Blok}},\ and\ \citenamefont
  {{Andati}}}]{2020ascl.soft06014J}%
  \BibitemOpen
  \bibfield  {author} {\bibinfo {author} {\bibfnamefont {G.~I.~G.}\
  \bibnamefont {{J{\'o}zsa}}}, \bibinfo {author} {\bibfnamefont {S.~V.}\
  \bibnamefont {{White}}}, \bibinfo {author} {\bibfnamefont {K.}~\bibnamefont
  {{Thorat}}}, \bibinfo {author} {\bibfnamefont {O.~M.}\ \bibnamefont
  {{Smirnov}}}, \bibinfo {author} {\bibfnamefont {P.}~\bibnamefont {{Serra}}},
  \bibinfo {author} {\bibfnamefont {M.}~\bibnamefont {{Ramatsoku}}}, \bibinfo
  {author} {\bibfnamefont {A.~J.~T.}\ \bibnamefont {{Ramaila}}}, \bibinfo
  {author} {\bibfnamefont {S.~J.}\ \bibnamefont {{Perkins}}}, \bibinfo {author}
  {\bibfnamefont {D.~C.}\ \bibnamefont {{Moln{\'a}r}}}, \bibinfo {author}
  {\bibfnamefont {S.}~\bibnamefont {{Makhathini}}}, \bibinfo {author}
  {\bibfnamefont {F.~M.}\ \bibnamefont {{Maccagni}}}, \bibinfo {author}
  {\bibfnamefont {D.}~\bibnamefont {{Kleiner}}}, \bibinfo {author}
  {\bibfnamefont {P.}~\bibnamefont {{Kamphuis}}}, \bibinfo {author}
  {\bibfnamefont {B.~V.}\ \bibnamefont {{Hugo}}}, \bibinfo {author}
  {\bibfnamefont {W.~J.~G.}\ \bibnamefont {{de Blok}}},\ and\ \bibinfo {author}
  {\bibfnamefont {L.~A.~L.}\ \bibnamefont {{Andati}}},\ }\href@noop {}
  {\bibinfo {title} {{CARACal: Containerized Automated Radio Astronomy
  Calibration pipeline}}},\ \bibinfo {howpublished} {Astrophysics Source Code
  Library, record ascl:2006.014} (\bibinfo {year} {2020})\BibitemShut {NoStop}%
\bibitem [{\citenamefont {Sihlangu}\ \emph {et~al.}(2022)\citenamefont
  {Sihlangu}, \citenamefont {Oozeer},\ and\ \citenamefont {Bassett}}]{RFI}%
  \BibitemOpen
  \bibfield  {author} {\bibinfo {author} {\bibfnamefont {I.}~\bibnamefont
  {Sihlangu}}, \bibinfo {author} {\bibfnamefont {N.}~\bibnamefont {Oozeer}},\
  and\ \bibinfo {author} {\bibfnamefont {B.}~\bibnamefont {Bassett}},\ }in\
  \href {https://doi.org/10.46620/rfi22-003} {\emph {\bibinfo {booktitle}
  {Proceedings of RFI 2022}}}\ (\bibinfo  {publisher} {International Union of
  Radio Science (URSI)},\ \bibinfo {year} {2022})\ \Eprint
  {https://arxiv.org/abs/2211.08879} {arXiv:2211.08879 [astro-ph.IM]}
  \BibitemShut {NoStop}%
\bibitem [{\citenamefont {Peek}\ \emph {et~al.}(2011)\citenamefont {Peek},
  \citenamefont {Heiles}, \citenamefont {Douglas}, \citenamefont {Lee},
  \citenamefont {Grcevich}, \citenamefont {{Stanimirovi{\'c}}}, \citenamefont
  {Putman}, \citenamefont {Korpela}, \citenamefont {Gibson}, \citenamefont
  {Begum}, \citenamefont {Saul}, \citenamefont {Robishaw},\ and\ \citenamefont
  {{Kr{\v{c}}o}}}]{HIRFI}%
  \BibitemOpen
  \bibfield  {author} {\bibinfo {author} {\bibfnamefont {J.~E.~G.}\
  \bibnamefont {Peek}}, \bibinfo {author} {\bibfnamefont {C.}~\bibnamefont
  {Heiles}}, \bibinfo {author} {\bibfnamefont {K.~A.}\ \bibnamefont {Douglas}},
  \bibinfo {author} {\bibfnamefont {M.-Y.}\ \bibnamefont {Lee}}, \bibinfo
  {author} {\bibfnamefont {J.}~\bibnamefont {Grcevich}}, \bibinfo {author}
  {\bibfnamefont {Z.}~\bibnamefont {{Stanimirovi{\'c}}}}, \bibinfo {author}
  {\bibfnamefont {M.~E.}\ \bibnamefont {Putman}}, \bibinfo {author}
  {\bibfnamefont {E.~J.}\ \bibnamefont {Korpela}}, \bibinfo {author}
  {\bibfnamefont {S.~J.}\ \bibnamefont {Gibson}}, \bibinfo {author}
  {\bibfnamefont {A.}~\bibnamefont {Begum}}, \bibinfo {author} {\bibfnamefont
  {D.}~\bibnamefont {Saul}}, \bibinfo {author} {\bibfnamefont {T.}~\bibnamefont
  {Robishaw}},\ and\ \bibinfo {author} {\bibfnamefont {M.}~\bibnamefont
  {{Kr{\v{c}}o}}},\ }\href {https://doi.org/10.1088/0067-0049/194/2/20}
  {\bibfield  {journal} {\bibinfo  {journal} {Astrophys. J. Suppl. Ser.}\
  }\textbf {\bibinfo {volume} {194}},\ \bibinfo {pages} {20} (\bibinfo {year}
  {2011})},\ \Eprint {https://arxiv.org/abs/1101.1879} {arXiv:1101.1879
  [astro-ph.GA]} \BibitemShut {NoStop}%
\bibitem [{\citenamefont {{Bechtol}}\ \emph {et~al.}(2015)\citenamefont
  {{Bechtol}} \emph {et~al.}}]{Bechtol2015}%
  \BibitemOpen
  \bibfield  {author} {\bibinfo {author} {\bibfnamefont {K.}~\bibnamefont
  {{Bechtol}}} \emph {et~al.},\ }\href
  {https://doi.org/10.1088/0004-637X/807/1/50} {\bibfield  {journal} {\bibinfo
  {journal} {Astrophys. J.}\ }\textbf {\bibinfo {volume} {807}},\ \bibinfo
  {pages} {50} (\bibinfo {year} {2015})},\ \Eprint
  {https://arxiv.org/abs/1503.02584} {arXiv:1503.02584} \BibitemShut {NoStop}%
\bibitem [{\citenamefont {Koposov}\ \emph {et~al.}(2015)\citenamefont {Koposov}
  \emph {et~al.}}]{Koposov_2015}%
  \BibitemOpen
  \bibfield  {author} {\bibinfo {author} {\bibfnamefont {S.~E.}\ \bibnamefont
  {Koposov}} \emph {et~al.},\ }\href
  {https://doi.org/10.1088/0004-637X/811/1/62} {\bibfield  {journal} {\bibinfo
  {journal} {Astrophys. J.}\ }\textbf {\bibinfo {volume} {811}},\ \bibinfo
  {pages} {62} (\bibinfo {year} {2015})}\BibitemShut {NoStop}%
\bibitem [{\citenamefont {Bartram}\ \emph {et~al.}(2021)\citenamefont {Bartram}
  \emph {et~al.}}]{ADMX1B}%
  \BibitemOpen
  \bibfield  {author} {\bibinfo {author} {\bibfnamefont {C.}~\bibnamefont
  {Bartram}} \emph {et~al.} (\bibinfo {collaboration} {ADMX}),\ }\href
  {https://doi.org/10.1103/PhysRevLett.127.261803} {\bibfield  {journal}
  {\bibinfo  {journal} {Phys. Rev. Lett.}\ }\textbf {\bibinfo {volume} {127}},\
  \bibinfo {pages} {261803} (\bibinfo {year} {2021})},\ \Eprint
  {https://arxiv.org/abs/2110.06096} {arXiv:2110.06096 [hep-ex]} \BibitemShut
  {NoStop}%
\bibitem [{\citenamefont {Lee}\ \emph {et~al.}(2020)\citenamefont {Lee},
  \citenamefont {Ahn}, \citenamefont {Choi}, \citenamefont {Ko},\ and\
  \citenamefont {Semertzidis}}]{CAPP2020}%
  \BibitemOpen
  \bibfield  {author} {\bibinfo {author} {\bibfnamefont {S.}~\bibnamefont
  {Lee}}, \bibinfo {author} {\bibfnamefont {S.}~\bibnamefont {Ahn}}, \bibinfo
  {author} {\bibfnamefont {J.}~\bibnamefont {Choi}}, \bibinfo {author}
  {\bibfnamefont {B.~R.}\ \bibnamefont {Ko}},\ and\ \bibinfo {author}
  {\bibfnamefont {Y.~K.}\ \bibnamefont {Semertzidis}},\ }\href
  {https://doi.org/10.1103/PhysRevLett.124.101802} {\bibfield  {journal}
  {\bibinfo  {journal} {Phys. Rev. Lett.}\ }\textbf {\bibinfo {volume} {124}},\
  \bibinfo {pages} {101802} (\bibinfo {year} {2020})},\ \Eprint
  {https://arxiv.org/abs/2001.05102} {arXiv:2001.05102 [hep-ex]} \BibitemShut
  {NoStop}%
\bibitem [{\citenamefont {Simon}\ \emph {et~al.}(2023)\citenamefont {Simon}
  \emph {et~al.}}]{Simon_2023}%
  \BibitemOpen
  \bibfield  {author} {\bibinfo {author} {\bibfnamefont {J.~D.}\ \bibnamefont
  {Simon}} \emph {et~al.},\ }\href {https://doi.org/10.3847/1538-4357/aca9d1}
  {\bibfield  {journal} {\bibinfo  {journal} {Astrophys. J.}\ }\textbf
  {\bibinfo {volume} {944}},\ \bibinfo {pages} {43} (\bibinfo {year}
  {2023})}\BibitemShut {NoStop}%
\end{thebibliography}%

\end{document}